\documentclass[11pt,superscriptaddress,reprint, preprintnumbers,nofootinbib,prd]{revtex4-1}
\usepackage[utf8]{inputenc}
\usepackage{graphicx}
\usepackage{bbold}
\usepackage{physics}
\usepackage{comment}
\usepackage[normalem]{ulem}  
\usepackage{mhchem}
\usepackage{xcolor}
\usepackage[breaklinks]{hyperref}
\hypersetup{colorlinks=true,allcolors=[rgb]{0.5,0.0,0.5}}
\usepackage{float}
\usepackage{subcaption}
\usepackage{makecell}

\usepackage{mathtools,slashed}

\usepackage{amsmath,amssymb,amsfonts}

\newcommand{\orcid}[1]{\href{https://orcid.org/#1}{#1}}

\newcommand{\ord}[1]{\mathcal{O}{(#1)}}
\newcommand{\beq}{\begin{equation}}
\newcommand{\eeq}{\end{equation}}
\newcommand{\bea}{\begin{eqnarray}}
\newcommand{\eea}{\end{eqnarray}}

\newcommand{\suppsection}[1]{
\vspace{0.4cm}              
\noindent{\bfseries #1}
\vspace{0.25cm}             
\par\nopagebreak            
}

\begin{document}

\title{One person's background is another's signal: \\precision $\boldsymbol{\beta}$-spectroscopy with the \ce{^{14}C} events\\ of Borexino and JUNO}

\author{Julia Gehrlein}
\email{julia.gehrlein@colostate.edu}
\thanks{\orcid{0000-0002-1235-0505}}
\affiliation{Physics Department, Colorado State University, Fort Collins, CO 80523, USA}

\author{Iwan Morton-Blake}
\email{iblake@sjtu.edu.cn}
\thanks{\orcid{0000-0003-1511-8813}}
\affiliation{State Key Laboratory of Dark Matter Physics, Tsung-Dao Lee Institute \& School of Physics and Astronomy, Shanghai Jiao Tong University, Shanghai 200240, China}
\affiliation{Key Laboratory for Particle Astrophysics and Cosmology (MOE) \& Shanghai Key Laboratory for Particle Physics and Cosmology, Shanghai Jiao Tong University, Shanghai 200240, China}

\author{Jo\~ao Paulo Pinheiro}
\email{joaopaulo.pinheiro@sjtu.edu.cn}
\thanks{\orcid{0000-0002-6536-2040}}
\affiliation{State Key Laboratory of Dark Matter Physics, Tsung-Dao Lee Institute \& School of Physics and Astronomy, Shanghai Jiao Tong University, Shanghai 200240, China}
\affiliation{Key Laboratory for Particle Astrophysics and Cosmology (MOE) \& Shanghai Key Laboratory for Particle Physics and Cosmology, Shanghai Jiao Tong University, Shanghai 200240, China}

\date{\today}

\begin{abstract}
Liquid-scintillator neutrino detectors record $\beta$ decays of intrinsic
\ce{^{14}C} at rates ranging from tens of Hz to kHz. These decays are an irreducible background to sub-MeV solar-neutrino measurements, yet they constitute the largest \ce{^{14}C} sample ever collected: Borexino has
$\ord{10^{10}}$ decays on tape, and JUNO will accumulate $\ord{10^{12}}$ events, compared with
the $\ord{10^{7}}$ events recorded at dedicated $\beta$-spectrometers. Using published rates, exposures, and detector resolutions, we  project the reach of these data sets. The \ce{^{14}C} transition is 
particularly well suited to measuring weak magnetism and thereby testing
the conserved vector current
hypothesis of the Standard Model. We find that JUNO could determine the weak-magnetism contribution to the $\beta$-decay spectrum with $0.4\%$ precision, a factor of fifteen better than the current best
measurement,
provided that the low-energy spectrum is calibrated and released. With the shape
factor fixed by the conserved-vector-current relation, the same spectrum can probe light new physics
including a keV-scale sterile neutrino mixed with $\nu_e$ and neutrinophilic pseudoscalar or vector mediators, each of which distorts the $\beta$ decay spectrum.
No dedicated experimental run is required, because the data either already exist or will be collected as a by-product of standard operation.
\end{abstract}

\maketitle

\section{Introduction}
Studies of neutrinos at low energy require detectors with low thresholds, high efficiency, and good energy resolution because neutrino interaction cross sections are small. Liquid-scintillator (LS) detectors meet these requirements and have enabled precision measurements of neutrino oscillations and  observations of neutrinos from various sources~\cite{Borexino:2008gab,DayaBay:2007fgu,Piepke:2001tg,LSND:1996jxj}. Among them, Borexino performed precision solar-neutrino spectroscopy over a broad energy range~\cite{Borexino:2013zhu,Borexino:2017rsf,Borexino:2017uhp,BOREXINO:2018ohr,BOREXINO:2023ygs}, while JUNO is designed to determine the neutrino mass ordering and precision oscillation parameters with reactor antineutrinos, and is also sensitive  to solar, supernova, and low-energy atmospheric neutrinos~\cite{JUNO:2015zny,JUNO:2025gmd,JUNO:2023zty,JUNO:2023dnp,JUNO:2022lpc,JUNO:2021tll}.

Despite these  successes, LS detectors face a major challenge in observing neutrinos at energies below 160 keV. Since
organic liquid scintillators are dominantly composed of carbon, they
contain an intrinsic background coming from the radioisotope \ce{^{14}C},
which decays via beta decay into nitrogen with a half-life of 5730\,years and a
Q-value of $Q = 156$\,keV.
These beta decays of \ce{^{14}C} are the dominant contribution to low-energy events
at LS detectors~\cite{Borexino:1998eqi,Chen:2023xhj}, exceeding the solar-neutrino flux by 
several orders of magnitude for neutrino energies in this range.

Although \ce{^{14}C} decays are an unwanted background for standard oscillation
studies, their sample size is unprecedented. Borexino recorded $\ord{10^{10}}$ $\ce{^{14}C}$ decays and JUNO is expected to record $\ord{10^{12}}$, compared to $\ord{10^{7}}$ events in the most precise dedicated $\beta$ spectrum measurements~\cite{Singh:2023ybo}. 

The $\ce{^{14}C}\to\ce{^{14}N}$ transition is special, as it is  an allowed Gamow--Teller decay whose leading matrix element is accidentally suppressed by destructive interference in the $A=14$ system. 
The same suppression, which causes the long half-life, also enhances the normally subleading weak-magnetism contribution
by about two orders of magnitude, making it observable at the percent level. Under the conserved-vector-current (CVC) hypothesis, weak magnetism is related to an electromagnetic $M1$ transition. The  $\beta $ decay spectrum therefore provides a direct test of CVC. 

Once this contribution is fixed, the spectrum also becomes a sensitive probe of light new physics. 
As a concrete example, we consider a sterile neutrino produced in $\beta$ decay through mixing with the electron neutrino; new vector or pseudoscalar mediators coupled to neutrinos are discussed in the supplementary material. 
A sterile neutrino produces a kink below the endpoint, while light mediators distort the spectrum over the full energy range.

We focus on the LS detectors Borexino and JUNO, which combine large $\ce{^{14}C}$ samples with low-energy capability. 
For both experiments, the data required for this study already exist, 
or will exist, as an unavoidable by-product of
standard operations, as \ce{^{14}C} decays are continuously recorded. 
Hence, there is no need for a dedicated run to pursue this analysis.  Borexino recorded $\ord{10^{10}}$
\ce{^{14}C} decays over its lifetime of $\simeq\!9.9$\,yr, but only the integrated
rate and a limited characterization of the spectrum have been made
public~\cite{Borexino:2009awt,BOREXINO:2018ohr}, while the calibrated spectrum below the
solar-neutrino analysis threshold has not been released. The same is currently true
for the JUNO experiment, whose \ce{^{14}C} sample is presently treated as a background.
Our results are therefore sensitivity projections based on published rates, exposures, detector resolutions, and calibration performance rather than fits to released low-energy spectra.

This manuscript is organized as follows.
Section~\ref{sec:decay} reviews the theory of the \ce{^{14}C} beta-decay and the
origin of its spectral shape factor. The experimental configurations and the
statistical analysis are described in Section~\ref{sec:analysis}.
Section~\ref{sec:results_shape} presents the main result of this work, the
sensitivity of Borexino and JUNO to the shape-factor slope and therefore to weak
magnetism, together with the impact of the systematic uncertainties and  the
analysis threshold. 
Section~\ref{sec:bsm} uses the same spectrum, with the shape factor fixed by CVC, to project constraints on a keV-scale sterile neutrino. We
conclude in Section~\ref{sec:conclusion}. 
 The supplementary material describes the
treatment of the pile-up background, the analysis and results of neutrinophilic mediators, 
 and the analytical expressions for the decay rates. 

\section{Beta Decay of \ce{^{14}C}}
\label{sec:decay}
\subsection{The \ce{^{14}C} ground-state transition}
\label{sec:c14decay}
The radioisotope \ce{^{14}C} is present in organic liquid scintillators at the
level of $\ce{^{14}C}/\ce{^{12}C} \sim 10^{-17}-10^{-18}$  relative to the stable \ce{^{12}C} isotope~\cite{BOREXINO:2018ohr,JUNO:2015zny,Chen:2023xhj}.
This  ratio is strongly depleted compared to
the atmospheric ratio of $\sim\!1.2\times10^{-12}$, as  the carbon in LS detectors originates
from ancient petroleum~\cite{BOREXINO:2018ohr}. \ce{^{14}C} undergoes $\beta^-$ decay to
\ce{^{14}N} with a half-life of $5.73\times10^{3}$\,yr and a $Q$-value
$Q = 156.476(4)$\,keV~\cite{Wang:2021xhn}. The decay proceeds essentially
$100\%$ to the \ce{^{14}N} ground state, since the first excited nuclear level lies at
$2.31$\,MeV, far above $Q$, so no $\gamma$ cascade accompanies the electron \cite{Ajzenberg-Selove:1991zdi}.
More importantly,  $\ce{^{14}C}(0^+)\to\ce{^{14}N}(1^+)$ is a pure Gamow--Teller (GT)
transition ($\Delta J = 1$, no parity change). This means that the  matrix element for the Fermi transition
vanishes, $M_F = 0$. 
Although this is an allowed GT transition, destructive interference among $A=14$ nuclear-structure contributions suppresses its matrix element and produces an anomalously long half-life 
\cite{Kutschera_2019,Maris:2011as}.

\subsection{Beta decay spectral shape}

The differential decay rate for the
$\ce{^{14}C} \to \ce{^{14}N} + e^- + \bar{\nu}_e$ transition is given by (see also Eq.~\eqref{eq:SM_exact})
\begin{equation}
\frac{dN}{dE_e} \propto p_e\, E_e\, F(Z_D,E_e-V_0)\, R^\prime(E_e)\, \,C(E_e)\,(Q-T)^2 \,,
\label{eq:beta}
\end{equation}
where $E_e = T + m_e$ is the total energy of the electron with $T$ its kinetic energy, $p_e = \sqrt{E_e^2 - m_e^2}$ is its momentum, $m_e$ its mass, and $Q$ is the released 
energy. The Fermi function $F(Z_D,E_e-V_0)$ (see
Supplementary Material, Eq.~\eqref{eq:fermi_rel}) corrects for the Coulomb interaction
between the emitted electron and the daughter nucleus~\cite{Fermi:1934hr}, with
$Z_D = 7$ the charge of the \ce{^{14}N} daughter. 
Inside the Fermi function, the electron  energy is shifted by the atomic screening potential $V_0$ of the
daughter atom, 
\begin{align}
E_e \rightarrow E_e - V_0\;\text{(for neutral }{}^{14}\text{N)}, \,\,\\
\text{with } V_0 &= N(Z_D)\,\alpha^2 Z_D^{4/3}\, m_e \,,
\label{eq:screening}
\end{align}
where $N(Z_D)$ is a tabulated function of the nuclear charge~\cite{behrens1982electron}, which
for the neutral \ce{^{14}N} daughter gives $V_0 = 0.495$\,keV~\cite{Wietfeldt:1994hw}, and $\alpha$ is the fine-structure constant.

The factor $R^\prime(E_e)$ collects the
radiative corrections, as introduced in Eq.~\eqref{eq:Rprime}, and $C(E_e)$ is the $\beta$ decay spectral shape factor, whose leading energy dependence arises from weak magnetism,
discussed in Sec.~\ref{sec:shapefactor}. 
The finite-nuclear-size correction is contained in $F$, see Eq.~\eqref{eq:fermi_rel}, 
it  modifies the point-nucleus Fermi function by less than 0.02\% over the region of interest~\cite{Ludl:2016ane}. 
\subsection{Spectral shape factor and weak magnetism}
\label{sec:shapefactor}

The momentum dependence of the nuclear matrix elements is encoded effectively in the shape factor $C(E_e)$, which for $\ce{^{14}C}$ is accurately described by a linear form
\cite{behrens1982electron,Wietfeldt:1994hw},
\begin{equation}
\;C(E_e) = 1 + a\,T\,, \qquad T = E_e - m_e\,,
\label{eq:shape}
\end{equation}
with $T$ the electron kinetic energy in MeV, and $a$ is the slope of the spectral shape factor, which we will constrain in Sec.~\ref{sec:results_shape}.

In a generic allowed $\beta$-decay, $C(E_e)$ is dominated by the interference between
the Gamow--Teller $\langle GT \rangle$ and the weak-magnetism (WM) operators \cite{Wietfeldt:1994hw},
\begin{equation}
C(E_e) \simeq 1 + \frac{4}{3 m_\mathcal{A}}
\frac{\langle WM \rangle}{\langle GT \rangle}
\left( E_e - \frac{E_0}{2} - \frac{m_e^2}{E_e} \right) ,
\label{eq:CH}
\end{equation}
with $E_0=Q+m_e$ the total decay energy and $m_\mathcal{A}$ the mass of the parent nucleus.

The conserved vector current (CVC) hypothesis states that the weak vector current
and the isovector part of the electromagnetic current belong to the same isospin
multiplet. The weak-magnetism matrix element of the \ce{^{14}C} decay is therefore
equal to the $M1$ matrix element of the electromagnetic decay of its isobaric
analogue, the $0^+$, $T=1$ level of \ce{^{14}N} at $E_\gamma = 2.313$\,MeV, to the
$1^+$ ground state, $\langle WM \rangle = \langle M1 \rangle$
\cite{Wietfeldt:1994hw}. The measured width of this $\gamma$-transition, $\Gamma_{M1} = (6.7 \pm 0.3)\times 10^{-3}$\,eV
\cite{Ajzenberg-Selove:1991zdi}, fixes $\langle M1 \rangle$ through
\begin{equation}
\Gamma_{M1} = \frac{1}{6}\,\alpha\, E_\gamma^3\,
\frac{\langle M1 \rangle^2}{m_\mathcal{A}^2}\,,
\end{equation}
while $\langle GT \rangle$ follows from the measured half-life.

The hybrid evaluation of Ref.~\cite{Wietfeldt:1994hw} assumes CVC, fixing
$\langle WM \rangle$ from the $M1$ width and $\langle GT \rangle$ from the half-life,
and gives $a_{\rm th,1} = -0.38 \pm 0.04$\,MeV$^{-1}$.
Shell-model calculations instead compute all matrix elements from the nuclear wave
functions, and can therefore check whether CVC holds. Ref.~\cite{Garcia:1995zz} obtains
$a_{\rm th,2} = -0.37 \pm 0.04$\,MeV$^{-1}$, but finds that the $\beta$ decay data and the
$M1$ width cannot be described simultaneously with a single $M1$ matrix element, as CVC requires
\cite{Garcia:1995zz,Towner:2005qc}. Ref.~\cite{Towner:2005qc} resolves this
discrepancy with an improved treatment of the nuclear operators
and obtains $a$ between $-0.41 $\,MeV$^{-1}$ and $-0.46$\,MeV$^{-1}$, depending on the nuclear model,
summarized as $a_{\rm th,3} \simeq -0.43$\,MeV$^{-1}$.

On the experimental side, Ref.~\cite{Wietfeldt:1994hw}
measured the spectrum using  a \ce{^{14}C}-doped germanium detector and obtained
 $a = -0.45 \pm 0.04$\,MeV$^{-1}$ in the
$100$--$160$\,keV window, limited by systematics associated with charge division and
background subtraction rather than by statistics. The most precise determination
available to date comes from the dedicated $4\pi$ silicon spectrometer of
Ref.~\cite{Singh:2023ybo}, 
\begin{equation}
a_{\rm exp} = -0.430 \pm 0.023~\text{MeV}^{-1}
\label{eq:a_exp}
\end{equation}
in the $25$--$145$\,keV window.  We note that the value extracted from the data of
Ref.~\cite{Singh:2023ybo} depends on the treatment of the Fermi function: including
atomic screening in $F$ shifts it to $a = -0.526 \pm 0.030$\,MeV$^{-1}$. This
approximately $20\%$ difference is much larger than the statistical uncertainty of either extraction and currently limits 
the accuracy of the theoretical interpretation of $a$;
we return to it in
Sec.~\ref{sec:shape_sens}.

A measurement of $a$ is therefore, at the same time, a test of CVC and of the
description of induced currents in a system where the contributions to the leading matrix element very
nearly cancel each other. It is complementary to a similar measurement in the same multiplet,
the shape factor of the $\ce{^{14}O}(0^+)\to\ce{^{14}N}(1^+)$ decay, which has been
determined to better than $3\%$ and found consistent with CVC-respecting shell-model
predictions \cite{George:2014yfa}.

In the following we adopt the fiducial value $a_0 = -0.43$\,MeV$^{-1}$, compatible
with $a_{\rm th,3}$ and Eq.~\eqref{eq:a_exp}. It defines the Asimov data set for the sensitivity of Borexino and JUNO to $a$, and is held fixed in the new physics searches.

\section{Analysis}
\label{sec:analysis}
 We focus on two LS detectors with low-energy thresholds: Borexino (Sec.~\ref{sec:borexino}) and JUNO (Sec.~\ref{sec:juno}). We apply the same statistical framework to both experiments, as described in Sec.~\ref{sec:stat}.

In both cases, the only non-negligible background included is the accidental pile-up of two and
three \ce{^{14}C} decays, recorded as a single event whose deposited energy is the
sum of the individual decay energies. We compute it from the measured single
rate and the trigger window, without any rejection efficiency, as described in
Supplementary Material~\ref{subsec:pileup}. Its impact depends on the analysis
threshold. 
For a threshold of $50$\,keV the pile-up rate density stays orders of
magnitude below the single-decay rate throughout the whole analysis window, and the
results are insensitive to pile-up. For a threshold of $100$\,keV only the high-energy tail of the single-decay spectrum is retained. There the double
pile-up spectrum is not falling, so the pile-up fraction grows with energy, reaching $2\%$ of the single-decay counts in the last bin.

\subsection{Borexino}
\label{sec:borexino}
The Borexino experiment detected solar neutrinos, geoneutrinos, and reactor antineutrinos at
the Laboratori Nazionali del Gran Sasso \cite{BOREXINO:2018ohr,Borexino:2019gps,Borexino:2010zht}.
It operated in three phases with a combined live-time of 3628.7\,days ($\simeq$9.9\,yr):
Phase\,I with 740.7\,days of running time and Phases\,II+III with a combined exposure of 2888.0\,days \cite{Borexino:2008fkj,Bellini:2011rx,Borexino:2017rsf,BOREXINO:2022abl}.

As discussed in the introduction, Borexino has not published its low-energy data set containing the \ce{^{14}C} events. For the analysis, we use the publicly available Phase-II $\ce{^{14}C}$ rate, scaled to the full Borexino exposure.
The measured \ce{^{14}C} rate is $40\pm2$\,Hz per 100\,t for Borexino Phase\,II~\cite{BOREXINO:2018ohr},
corresponding to a 5\% normalization uncertainty.
Other radioactive backgrounds are several orders of magnitude smaller than
the \ce{^{14}C} signal in the energy region of interest~\cite{BOREXINO:2018ohr}
and are neglected in this analysis. This corresponds to a total  of $N_{\rm BX} \simeq 1.25\times10^{10}$ events
before energy cuts, over all three phases.

The energy resolution of Borexino is parametrized as 
\begin{equation}
\frac{\sigma(E)}{E} = \frac{5\%}{\sqrt{E\,[\mathrm{MeV}]}}\,,
\label{eq:resBX}
\end{equation}
corresponding to $\sigma \approx 15.8$\,keV at $E = 100$\,keV \cite{Bellini:2016kau}.
We use an analysis window $T_{\rm thr}^{\rm BX} = 50$\,keV \cite{Borexino:2009awt} to
$T_{\rm hi} = 160$\,keV with a bin width of $\Delta E = 10$\,keV, 
yielding 11 analysis bins. 

\subsection{JUNO}
\label{sec:juno}
The JUNO detector consists of 20\,kt of liquid scintillator with an energy resolution parameterized by \begin{equation}
\sigma(E)/E=\sqrt{\Big(a_{\rm res}/\sqrt{E\,[\mathrm{MeV}]}\Big)^2 + b_{\rm res}^2 +\Big(c_{\rm res}/E\,[\mathrm{MeV}]\Big)^2},
\end{equation}
for the default values of the experiment, $a_{\rm res}(\%)=2.614$, $b_{\rm res}(\%)=0.640$ and $c_{\rm res}(\%)=1.205$ ~\cite{JUNO:2024fdc}.
At $E = 50$\,keV, this resolution corresponds to  $\sigma(E)/E \approx 27\%$.

We consider a projected run of 10\,years and an intrinsic \ce{^{14}C}
rate of 3500\,Bq~\cite{JUNO:2015zny}, yielding
$N_{\rm JUNO} \simeq 1.10\times10^{12}$  for 10 years of running.
For JUNO, we adopt a 
20\% uncertainty on the rate
based on Ref. \cite{Adam:2026cwd}.
The energy non-linearity of the scintillator response at these energies~\cite{JUNO:2026gur} is included as a nuisance parameter, see Sec.~\ref{sec:stat}.

We consider two choices of analysis threshold: 
(cs-1) $T_{\rm thr} = 50$\,keV motivated by Borexino's performance, and
(cs-2) $T_{\rm thr} = 100$\,keV, motivated by the JUNO low-energy, multi-messenger analysis threshold \cite{JUNO:2026gur}. 

\begin{table}[t]
\caption{Experimental configurations used in this work. The energy resolution $\sigma(E)/E$ is quoted at the analysis
threshold, $\sigma_\alpha$ is the normalization prior, $\Delta t$ is the
coincidence window of the pile-up calculation (Supplementary
Material~\ref{subsec:pileup}), and $f_1$ is the single-decay rate used in the pile-up calculation. Inputs are taken from
Refs.~\cite{BOREXINO:2018ohr,Bellini:2016kau,Borexino:2009awt,Borexino:2015qij,Mosteiro:2014kuj}
(Borexino) and
Refs.~\cite{JUNO:2015zny,JUNO:2024fdc,JUNO:2026gur,Adam:2026cwd,Fang:2019lej}
(JUNO).}
\label{tab:setups}
\centering
\footnotesize
\setlength{\tabcolsep}{4pt}
\begin{tabular}{lccc}
\hline
& BX & JUNO cs-1 & JUNO cs-2 \\
\hline
Exposure (yr) & $9.9$ & $10$ & $10$ \\
Rate $f_1$ (Hz) & $40$ & $3500$ & $3500$ \\
Decays & $1.25\times10^{10}$ & $1.10\times10^{12}$ & $1.10\times10^{12}$ \\
$\sigma(E)/E$ & $22\%$ & $27\%$ & $15\%$ \\
$T$ (keV) & $[50,160]$ & $[50,160]$ & $[100,160]$ \\
$\sigma_\alpha$ & $5\%$ & $20\%$ & $20\%$ \\
$\Delta t$ (ns) & $230$ & $300$ & $300$ \\
\hline
\end{tabular}
\end{table}
\subsection{Statistical analysis}
\label{sec:stat}

The sensitivity to a theoretical model is evaluated using a $\chi^2$ statistic with five nuisance
parameters profiled over
\begin{equation}
\begin{split}
\chi^2(\vec{\theta}) = \min_{\alpha,\,\varepsilon_s,\,\varepsilon_r,\,\delta_Q,\,\varepsilon_{\rm nl}}
\Biggl[&\sum_{i=1}^{N_{\rm bins}}
\frac{\bigl[N_i^{\rm obs} - (1+\alpha)\,N_i^{\rm th}\bigr]^2}
{N_i^{\rm obs}} \\
+ \left(\frac{\alpha}{\sigma_\alpha}\right)^{\!2}
+ \left(\frac{\varepsilon_s}{\sigma_s}\right)^{\!2}
&+ \left(\frac{\varepsilon_r}{\sigma_r}\right)^{\!2} + \left(\frac{\delta_Q}{\sigma_Q}\right)^{\!2}
+ \varepsilon_{\rm nl}^{2}
\Biggr]\,,
\end{split}
\label{eq:chi2}
\end{equation}
where $N_i^{\rm obs}$ is the Asimov data set and  $N_i^{\rm th}$ is the theoretical prediction.

The nuisance parameters in Eq.~\eqref{eq:chi2} are
the reconstructed linear energy scale $T_{\rm reco} = T_{\rm true}(1+\varepsilon_s)$,
the energy resolution  $\sigma^{\rm eff}(E) = \sigma(E)(1+\varepsilon_r)$, the overall normalization of the events $\alpha$,
the $\beta$ decay endpoint $Q^{\rm eff} = Q + \delta_Q$, and the nonlinear energy scale $\varepsilon_{\rm nl}$ described below. 
The prior widths are
$\sigma_s = 1\%$ on the energy scale,
$\sigma_r = 5\%$ on the energy resolution, and
$\sigma_Q = 0.05$\,keV  on the Q-value.
This choice of prior widths reflects the current experimental knowledge.
For the normalization of the events we use
$\sigma_\alpha = 5\%$ for the Borexino experiment which is taken directly from
the Borexino Phase\,II measurement of the \ce{^{14}C} rate in
Ref.~\cite{BOREXINO:2018ohr}. For JUNO we adopt $\sigma_\alpha=20\% $ \cite{Adam:2026cwd}.\footnote{
For an unconstrained normalization ($\sigma_\alpha\to\infty$), the  $1\sigma$ precision on $a$ changes by
less than $0.02\%$ in all configurations, and the sterile-neutrino limits change by
less than $0.1\%$ for Borexino and JUNO cs-1 and by less than $1\%$ for JUNO cs-2,
because the spectral shape constrains the normalization far better than either prior.}
The 1\% energy-scale uncertainty
$\sigma_s$ is representative of the calibration precision achieved by
large liquid-scintillator detectors, as demonstrated by the dedicated
Borexino calibration campaign~\cite{Back:2012awa}. A conservative 5\%
uncertainty on the resolution coefficient $\sigma_r$ accounts for residual
non-uniformities and model dependence in the detector response,
as reported in~\cite{Back:2012awa}. 
To account for additional nonlinear energy-scale uncertainty, which can be significant at low energies, we use dedicated Geant4 simulations~\cite{Agostinelli:2003} of electrons in liquid scintillator with varied Birks coefficients ($k_B$) to parameterize the rescaling
$T \to T\,[1-\varepsilon_{\rm nl}(a_{\rm nl}+b_{\rm nl}/(T+c_{\rm nl}))]$, with
$(a_{\rm nl}, b_{\rm nl}, c_{\rm nl}) = (0.060,\,2.40\,{\rm keV},\,10\,{\rm keV})$  fixed from the
simulations. The nuisance parameter enters Eq.~\eqref{eq:chi2} as a Gaussian pull with zero mean and unit width, and is restricted to $|\varepsilon_{\rm nl}| \leq 1$, corresponding to variations
of approximately $\pm40\%$ in $k_B$. 
The $Q$-value of \ce{^{14}C} is known to 4\,eV from the Atomic
Mass Evaluation~\cite{Wang:2021xhn}, $Q(^{14}\mathrm{C}) = 156.476(4)$\,keV;
we conservatively inflate this number by more than an order of magnitude and set
$\sigma_Q = 0.05$\,keV to accommodate possible residual mismodeling of the
detector energy calibration not fully absorbed by the energy-scale nuisance.

The five nuisance parameters are profiled over numerically,
restricted to $\pm5\sigma$ around their central values and each grid point is
minimized from three distinct starting points and the lowest $\chi^2$ is
retained, which we found necessary to avoid spurious local minima near the
contour.

The Asimov set is built from the single \ce{^{14}C} decay plus the accidental
pile-up of two and three decays, computed as described in Supplementary
Material~\ref{subsec:pileup} following Ref.~\cite{Chen:2023xhj}; the same pile-up
contribution is included in the theoretical prediction. The null hypothesis
corresponds to $a=a_0$ with no new physics.
$\vec{\theta}$ represents the free parameters
of the model. When analyzing the expected constraint on the slope factor in Sec.~\ref{sec:results_shape}, $\vec{\theta} = \{a\}$, for the analysis of a sterile neutrino in Sec.~\ref{sec:bsm} $\vec{\theta} = \{m_4,|U_{e4}|^2\}$ and
$\vec{\theta} = \{m_{\phi^\prime},\,g_{\phi'}\}$
for the analysis of pseudoscalar mediators and $\vec{\theta} = \{m_{Z^\prime},\,g_{Z'}\}$ for vector mediators in Supplementary Material Sec.~\ref{sec:mediators}.

The shape factor is treated differently in the two classes of analyses
performed here. In Sec.~\ref{sec:results_shape} the slope $a$ is the parameter
of interest, with the new-physics couplings  set to zero; the   precision interval quoted
there is defined by $\Delta\chi^2 = 1$ (one degree of freedom). 
In the
sterile-neutrino analysis of Sec.~\ref{sec:bsm} and in the mediator analyses of
the supplementary material, instead, we assume CVC. This fixes $\langle WM \rangle$, so  $a$ is treated as a Standard Model (SM) prediction and  is held fixed at the fiducial value
$a_0 = -0.43$\,MeV$^{-1}$ of Sec.~\ref{sec:shapefactor}, both in the Asimov data
set and in the theoretical prediction, rather than being  a nuisance parameter
of Eq.~\eqref{eq:chi2}. We quantify in Sec.~\ref{sec:syst} how the sensitivity
would change if this assumption were relaxed.

For the sterile neutrino and new mediator cases, we report the 90\%\,CL
exclusion contour defined by $\Delta\chi^2 \equiv \chi^2 = 4.61$
(two degrees of freedom) in the following.
We note that the contours are drawn at fixed mass, so that a single parameter is
effectively being bounded; quoting $4.61$ rather than the one-parameter value
$2.71$ is a conservative choice. Moreover, the physical boundary 
$g^2 \geq 0$ means the asymptotic $\chi^2$ distribution does not strictly apply.
At a fixed mass $m_0$, the bound on the coupling $\theta$ ($|U_{e4}|^2$ for the
sterile neutrino, coupling $g_X$ for the mediators) is the smallest excluded value,
\begin{equation}
\theta_{90}(m_0) \;\equiv\;
\min\bigl\{\,\theta > 0 \;:\; \chi^2(m_0,\theta) \geq 4.61 \,\bigr\} .
\label{eq:theta90}
\end{equation}

In our analysis, we additionally study the effects of individual nuisance parameters on the results. To this aim, we define  $\mathcal{N}_c \subseteq \{\alpha,
\varepsilon_s, \varepsilon_r, \delta_Q, \varepsilon_{\rm nl}\}$ as the subset of nuisance parameters
profiled over in a given configuration $c$ of the fit, the remaining ones
being held at zero together with their prior penalties. The profiled test
statistic is
\begin{eqnarray}
\chi^2_c(\vec\theta) \;&=&\; \min_{\{\eta_k\}_{k \in \mathcal{N}_c}}
\Bigg[
\sum_{i=1}^{N_{\rm bins}}
\frac{\bigl[N_i^{\rm obs} - N_i^{\rm th}(\vec\theta, \eta)\bigr]^2}{N_i^{\rm obs}}
\nonumber \\ 
&&\;+\; \sum_{k \in \mathcal{N}_c} \left(\frac{\eta_k}{\sigma_k}\right)^{\!2}
\Bigg] ,
\label{eq:chi2_config}
\end{eqnarray}
so that $c = \text{all}$ recovers Eq.~\eqref{eq:chi2} and $c = \text{stat}$
corresponds to $\mathcal{N}_c = \varnothing$. Removing one nuisance parameter $X$ evaluates the $\chi^2$
of Eq.~\eqref{eq:chi2_config} at $\eta_X = 0$, which is one point of the set over
which the full fit minimizes, so $\chi^2_{\rm all}(\vec\theta) \leq
\chi^2_{{\rm all}\setminus X}(\vec\theta)$ for every $\vec\theta$.
Profiling over a nuisance parameter lets the predicted spectrum deform along
the direction most similar to the distortion under test, so that it can absorb
part of it.
The sensitivity to the slope is quantified by $\sigma_a$, the half-width of the
$\Delta\chi^2 = 1$ interval of $a$, and the effect of removing a nuisance
parameter $X$ is measured by
\begin{equation}
R_X \equiv \frac{\sigma_a^{\rm all}}{\sigma_a^{{\rm all}\setminus X}} \geq 1\,,
\label{eq:Ra}
\end{equation}
and analogously $R_{\rm stat} = \sigma_a^{\rm all}/\sigma_a^{\rm stat}$ for the
statistics-only benchmark.

\section{Weak magnetism and a test of CVC}
\label{sec:results_shape}

\subsection{Sensitivity to the shape-factor slope}
\label{sec:shape_sens}

\begin{figure}[t]
\centering
\includegraphics[width=\columnwidth]{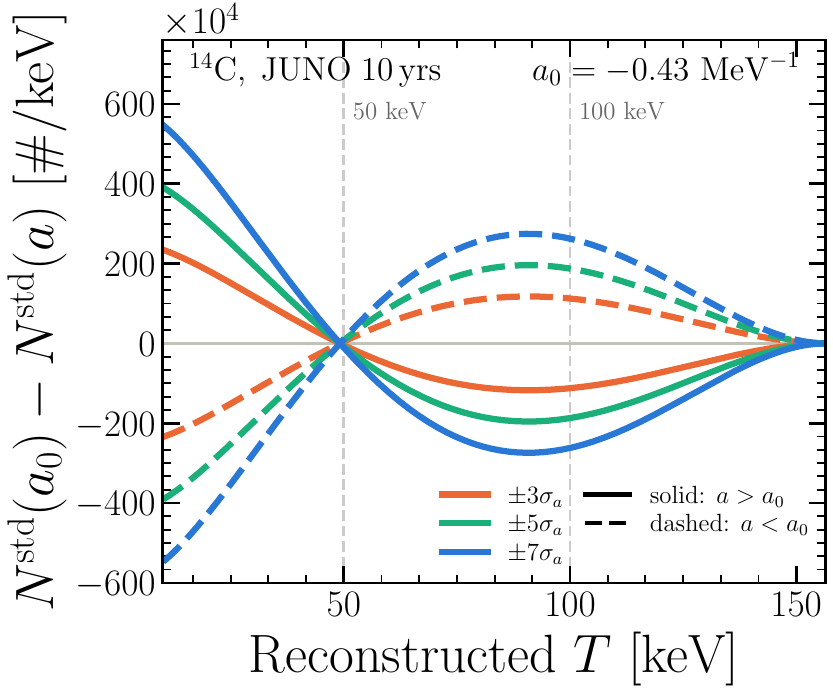}
\caption{%
Difference $N^{\rm std}(a_0)-N^{\rm std}(a)$ between the expected \ce{^{14}C} event
counts at the fiducial slope $a_0=-0.43$\,MeV$^{-1}$ and at six displaced values
$a = a_0 \pm k\,\sigma_a$, as a function of the reconstructed kinetic energy $T$, for
the full 10-yr exposure of JUNO. Here $\sigma_a$ is the expected JUNO cs-1 uncertainty on $a$ from
Eq.~\eqref{eq:a_results}. Colors denote $k = 3$ (orange), $5$ (green) and $7$ (blue);
solid lines correspond to $a > a_0$ and dashed lines to $a < a_0$. The vertical grey
lines mark the analysis thresholds of $50$ and $100$\,keV. The spectrum is shown down
to $10$\,keV, below both thresholds.}
\label{fig:shape_diff_JUNO}
\end{figure}

We first consider the  standard-physics information contained in the \ce{^{14}C} spectrum 
The
observable is the shape-factor slope $a$ of Eq.~\eqref{eq:shape}, and through
it the weak-magnetism form factor of the $A=14$ system.

Figure~\ref{fig:shape_diff_JUNO} shows how the
event spectrum responds   to a change in
$a$. We plot $N^{\rm std}(a_0) - N^{\rm std}(a)$ for JUNO (10\,yr) as a
function of the kinetic energy of electrons $T$, for six values of $a$ around the fiducial $a_0$. They
correspond to three displacements of increasing size, each taken in both
directions. 

All six curves cross zero at $T\simeq49$\,keV. This follows from fitting the
normalization $\alpha$ together with $a$. Both spectra are rescaled to the same total
number of events,
$N^{\rm std}(T;a) = N_{\rm tot}\,S(T)(1+aT)/\!\int S(T')(1+aT')\,dT'$, with
$S(T)$ the unshaped spectrum. Setting
$N^{\rm std}(T;a_1)=N^{\rm std}(T;a_2)$ for $a_1\neq a_2$ then gives
$T=\langle T\rangle\equiv\int T\,S(T)\,dT/\int S(T)\,dT\simeq49.1$\,keV, the
mean kinetic energy of the spectrum. The shape factor tilts the spectrum
linearly in $T$ and moves events from low to high energy without changing
their total number. The mean is the one point left fixed by such a
reweighting.

Away from the crossing point the difference grows on both sides. It reaches
$2.3\times10^6$ counts per keV for the smallest displacement and $5.5\times10^6$ for
the largest at $T=10$\,keV, and it grows fastest towards low energy, where the statistics are
largest. For this reason the figure extends down to $10$\,keV, well below the
thresholds assumed in Sec.~\ref{sec:analysis}. Most of the information on $a$ lies in the low-energy part of the spectrum, much of which is excluded by the thresholds considered here. A threshold of
$50$\,keV lies essentially at the crossing point, so Borexino and JUNO cs-1
retain only the high-energy side of the distortion. The cs-2 threshold of
$100$\,keV keeps only its falling tail. Hence, the reach on $a$ is dominantly limited
by the analysis threshold.

\begin{figure}[t]
\centering
\includegraphics[width=0.85\columnwidth]{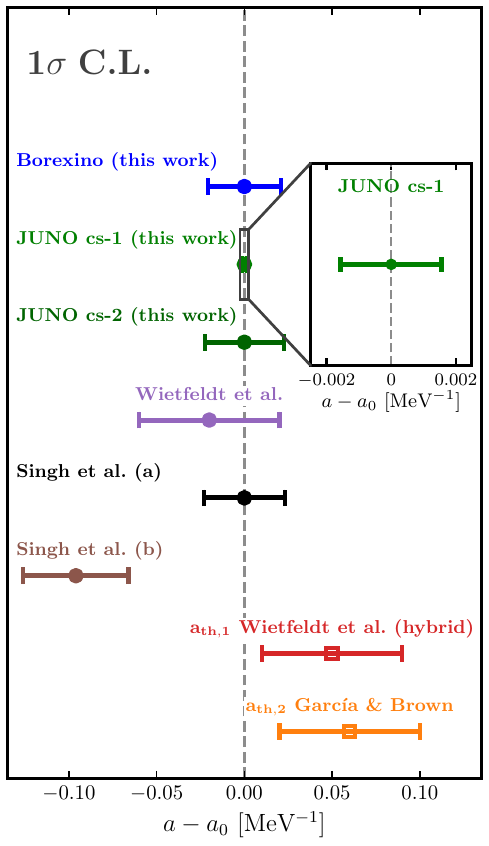}
\caption{Expected $1\sigma$ ($\Delta\chi^2=1$) precision on the \ce{^{14}C} shape-factor
slope $a$ for Borexino and the two JUNO threshold configurations (this work; central
value fixed at the fiducial $a_0=-0.430$\,MeV$^{-1}$), compared with existing
determinations: the two Fermi-function variants of \citet{Singh:2023ybo}, labeled (a) for
$F_0 L_0$ and (b) for $F_0 L_0^*$; \citet{Garcia:1995zz}; and \citet{Wietfeldt:1994hw},
shown both as the measured slope and as the hybrid CVC evaluation of the same work. 
Filled circles denote experimental results, open squares theoretical calculations.
All intervals are quoted at $1\sigma$.}
\label{fig:shape}
\end{figure}

Profiling over the normalization, linear and nonlinear energy scales,
energy resolution and $Q$-value, we obtain the $1\sigma$
($\Delta\chi^2 = 1$) intervals shown in Fig.~\ref{fig:shape},
\begin{align}
\text{Borexino:}   \quad a &= -0.430 \pm \,0.021~\text{MeV}^{-1}, \nonumber\\
\text{JUNO (cs-1):}\quad a &= -0.430 \pm \,0.0016~\text{MeV}^{-1}, \label{eq:a_results}\\
\text{JUNO (cs-2):}\quad a &= -0.430 \pm \,0.023~\text{MeV}^{-1}. \nonumber
\end{align}
The Borexino and JUNO cs-1 configurations determine $a$ to $4.9\%$ and $0.4\%$
respectively, i.e.\ a factor of $1.1$ and $15$ more precise than the existing measurement of
Eq.~\eqref{eq:a_exp}. This reach arises from the combination of large statistics
and a broad retained energy range. The precision is finer than the spread among
the nuclear-structure calculations of Sec.~\ref{sec:shapefactor}, and  than
the shift induced by the treatment of the Fermi function in the extraction of
Eq.~\eqref{eq:a_exp}, so that at this level the accuracy of $a$ would be limited
by the theoretical description of the spectrum rather than by the data. The JUNO
cs-2 configuration behaves very differently and is discussed in
Sec.~\ref{sec:threshold}.

Since $a \propto \langle WM \rangle / \langle GT \rangle$ and $\langle GT \rangle$ is
fixed by the half-life, the precision on $a$ translates 
directly into a precision on the weak-magnetism matrix element. This can be compared with the electromagnetic side where the measured $M1$ 
width $\Gamma_{M1}$ has a $4.5\%$
uncertainty~\cite{Ajzenberg-Selove:1991zdi}, which translates into a $2.3\%$
uncertainty on $\langle M1 \rangle \propto \Gamma_{M1}^{1/2}$~\cite{Towner:2005qc}. In the transition where the Gamow–Teller cancellation makes the shape factor largest, JUNO cs-1 would therefore constrain weak magnetism more precisely than the $M1$ transition does. A value of $a$ that differs from the CVC prediction would either indicate a violation of CVC or an incomplete treatment of the subleading matrix elements. At present, however, the prediction is limited more by the spread among the nuclear-structure calculations (of order 10–15\% in $a$) than by the $M1$ width. Testing CVC at this level therefore also requires improved calculations of the $A=14$ matrix
elements and a more precise 
measurement of the $M1$ transition.

\subsection{Impact of systematic uncertainties}
\label{sec:syst_a}

\begin{figure}
\centering
\includegraphics[width=\columnwidth]{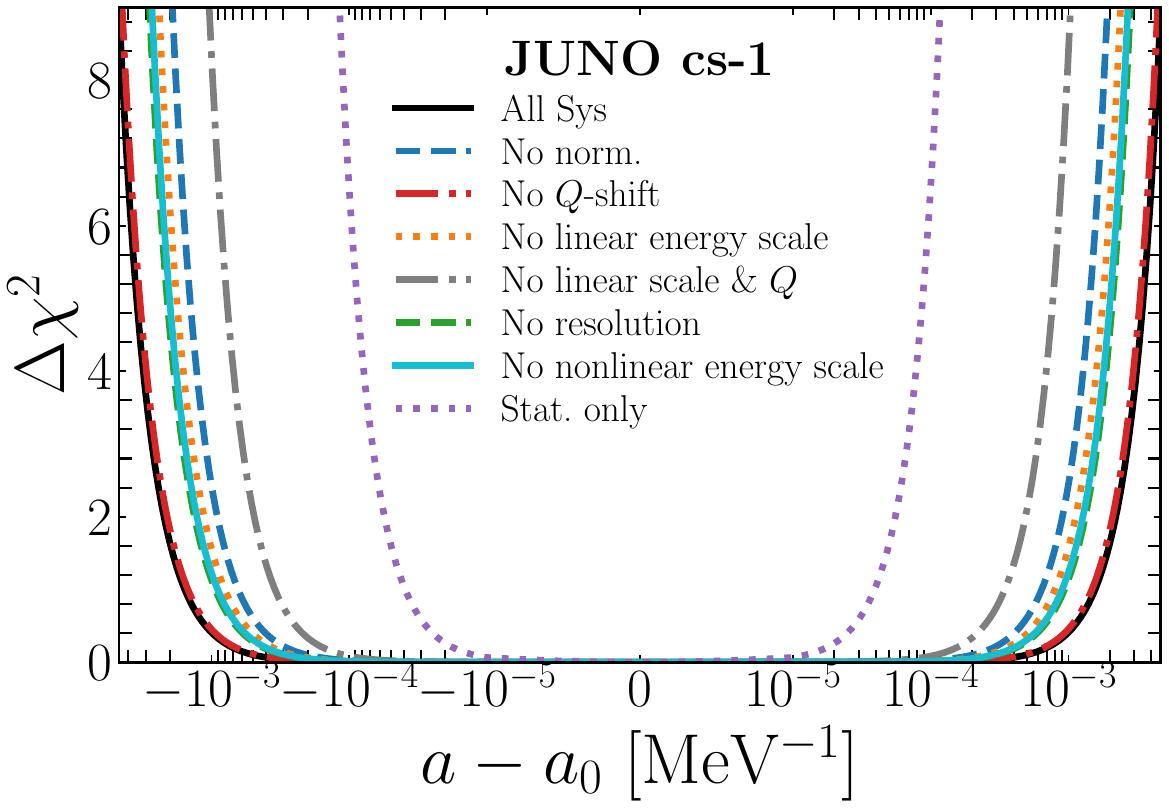}
\caption{%
Impact of each nuisance parameter on the sensitivity to the shape-factor slope
$a$ for JUNO (cs-1). We show $\Delta\chi^2$ as a function of $a-a_0$. 
The solid black curve is the reference fit, in which the
five nuisance parameters of Sec.~\ref{sec:analysis} 
(normalization, energy
scale, energy resolution,  $Q$-value, and nonlinear energy scale) are profiled over. Each colored
curve is obtained by removing a single nuisance parameter, and the gray dash-dotted curve removes the energy scale and the $Q$-value together, 
while the dotted purple curve is the statistics-only limit.}
\label{fig:sys_a_JUNO}
\end{figure}

Some of the nuisance parameters introduced in Sec.~\ref{sec:stat} can partially
mimic a change of the slope. To identify which of them limits the determination
of $a$, we repeat the fit while turning off the nuisance parameters one at a
time, i.e.\ fixing a given parameter to its central value and dropping its prior
penalty from Eq.~\eqref{eq:chi2}.

The result for JUNO (cs-1) is shown in
Fig.~\ref{fig:sys_a_JUNO}. We denote with $\sigma_a^{\rm all}$ the expected uncertainty on $a$ from JUNO cs-1 from Eq.~\eqref{eq:a_results} when the nuisance parameters are profiled over.

The  $Q$-value nuisance parameter
has little effect on the expected uncertainty in $a$.
Within the analysis window, a shift of the reconstructed energy scale and a
shift of the endpoint both amount, to a good approximation, to a rigid
displacement of the falling spectrum in $T$, so that when the $Q$-value is removed the
energy scale reproduces its effect. Accordingly, the  ``No
$Q$-shift'' curve is almost indistinguishable from the all-systematics curve,
with  $R_{\delta_Q} = 1.06$, while removing the energy scale gives $R_{\varepsilon_s} = 2.0$ and removing both together gives $R = 4.5$.

The energy resolution and the nonlinear energy scale have a similar impact. A change of the resolution
redistributes events along the spectrum in a way that is similar to a change of
the slope of $C(E_e)$, so that the two are partially degenerate. Removing it
improves the precision on $a$ by a factor $R_{\varepsilon_r} = 1.7$;  removing the nonlinear energy scale nuisance gives a similar improvement. 

The normalization is the 
most consequential nuisance parameter for the slope measurement: removing it improves the precision by a factor $R_\alpha = 2.4$.  A change in the
slope $a$ also changes the integral of the spectrum, so it can be partially
compensated by a rescaling of the overall rate. 

Finally, comparing with the statistics-only benchmark, the nuisance parameters
weaken the precision on $a$ by a factor $R_{\rm stat} = 40$, from
$3.9\times10^{-5}$\,MeV$^{-1}$ to $1.6\times10^{-3}$\,MeV$^{-1}$. This
degradation is driven by the normalization, the linear and nonlinear energy scales and the energy resolution. Even with
all systematics, $\sigma_a$ is about $15$ times smaller than the width of the
external prior, $\sigma_a^{\rm ext} = 2.3\times10^{-2}$\,MeV$^{-1}$
\cite{Singh:2023ybo}, while for Borexino it is comparable to it ($\sigma_a^{\rm all} = 2.1\times10^{-2}$\,MeV$^{-1}$).

\subsection{Dependence on the analysis threshold}
\label{sec:threshold}

The JUNO cs-2 configuration is no more constraining than
the existing determination of Eq.~\eqref{eq:a_exp}. Raising the threshold to
$100$\,keV removes the low-energy part of the spectrum, which carries most of
the information on $a$ (Fig.~\ref{fig:shape_diff_JUNO}), and reduces the
statistics. In the retained region the single-decay spectrum falls steeply while
the double pile-up does not, so the pile-up becomes a larger fraction of the
counts, up to $2\%$ in the last bin, and the signal-to-background ratio decreases (Supplementary
Material~\ref{subsec:pileup}). In addition, the remaining spectrum becomes
largely degenerate with the combination of the normalization and the
linear and nonlinear energy-scale nuisance parameters, so that the statistical advantage of JUNO is
lost. The reach on the shape factor is therefore set by the analysis threshold
rather than by the exposure.
A change in $a$ moves events from low to high energy without changing their total number. A low threshold makes it possible to
observe the peak, the crossing point and the valley, so  an overall normalization shift cannot reproduce the distortion.


\section{Sterile neutrino}
\label{sec:bsm}

The high statistics, well-understood spectral shape, and pure Gamow--Teller
character of the \ce{^{14}C} decay make it a clean laboratory for light new
physics searches below its endpoint. In this section we focus on a keV-scale
sterile neutrino produced through mixing, with the shape factor fixed by CVC as
described in Sec.~\ref{sec:stat}. The case of a neutrinophilic mediator radiated off the neutrino line
in the decay, either a pseudoscalar $\phi'$ or a vector $Z'$, is discussed in
Supplementary Material~\ref{sec:mediators}.

\subsection{Model}
\label{sec:sterile}

We extend the SM with one gauge-singlet fermion 
$N$ coupled through the neutrino portal,
\begin{equation}
\mathcal{L} \supset -\,y_\alpha\,\bar L_\alpha \tilde H N
\;-\;\tfrac{1}{2}\,m_N\,\bar N^c N \;+\;\mathrm{h.c.},
\label{eq:portal}
\end{equation}
which after electroweak symmetry breaking yields a heavy mass eigenstate
$\nu_4 \simeq N$ with active mixture $U_{e4}$ and mass $m_N\simeq m_4$, so that
$\nu_e = \sum_{i=1}^{3} U_{ei}\nu_i + U_{e4}\nu_4$. We remain agnostic as to
whether $N$ is a Dirac or Majorana fermion, since $\beta$ decay is insensitive to the
neutrino nature. Such a state arises naturally in low-scale variants of the
type-I seesaw, e.g.\ the inverse or linear seesaw \cite{Mohapatra:1986bd,Malinsky:2009df,Dev:2012sg,Abada:2014vea}, where it participates in
the neutrino-mass generation, although we do not constrain our parameter space to reproduce the observed light neutrino masses. 

Whenever the emitted neutrino is the mostly-sterile state $\nu_4$, the electron
must share the reduced available energy $Q - m_4$. The decay rate therefore
becomes a superposition of the active component (massless-neutrino phase space)
and a heavy component (sterile phase space), weighted by the
mixing~\cite{Shrock:1980ct,Shrock:1981wq,Bolton:2019pcu},
\begin{eqnarray}
&&\frac{dN}{dT} \propto p_e\,E_e\,F\,R^\prime\,C
\Big[
(1-|U_{e4}|^2)\,(Q-T)^2+\nonumber \\
&&|U_{e4}|^2\,(Q-T)\sqrt{(Q-T)^2 - m_4^2}\,
\theta(Q - T - m_4)
\Big],\nonumber\\
\label{eq:sterile}
\end{eqnarray}
where $\theta$ is the Heaviside function enforcing the kinematic threshold. The
sterile component in the second line switches off for $T > Q - m_4$, producing a characteristic
kink in the electron spectrum at $T_{\rm kink} = Q - m_4$. The signal thus lives in the mass window
$m_4 \lesssim Q$. Because the fit profiles over the overall normalization, the sensitivity is driven primarily by the localized kink, which a smooth normalization shift cannot reproduce when it lies within the analysis window.

Endpoint experiments based on tritium probe sterile-neutrino masses only up to $Q=18.6$\,keV~\cite{Barry:2014ika,Ludl:2016ane,Arcadi:2018xdd,Canning:2022nye,Banerjee:2023lrk,Lauer:2024whe,KATRIN:2026ywk}. The larger $\ce{^{14}C}$ endpoint extends direct spectral searches to $m_4\lesssim156$\,keV. Existing kink searches span several $\beta$ decay isotopes and $Q$ values~\cite{Hiddemann:1995ce,Kraus:2012he,Belesev:2013cba,Abdurashitov:2017kka,Calaprice:1983qn,Holzschuh:2000nj,Derbin:1997ut,Holzschuh:1999vy,Schreckenbach:1983cg,Derbin:2018dbu,Galeazzi:2001py} (see Ref.~\cite{Bolton:2019pcu} for an overview). Cosmological, supernova, oscillation, and X-ray constraints provide additional information ~\cite{Vincent:2014rja,Krivonos:2024yvm,Roach:2022lgo,Suliga:2020vpz,Conrad:2011ce,Gariazzo:2017fdh,Dentler:2018sju,Dessert:2018qih,Drewes:2016upu,Boyarsky:2018tvu}. Our analysis is complementary as it directly probes the spectral kink near $m_4\sim100$\,keV in a high-statistics environment, where the only relevant background, the \ce{^{14}C} pile-up, is computed from the measured decay rate.\footnote{A related idea to use the beta-decays of the radioisotope \ce{^{39}Ar} which act as an intrinsic background for the argon-based DUNE experiment to search for keV-scale sterile neutrinos has been put forward in \cite{MooneyHNL39Ar}.}

\subsection{Sensitivity}
\label{sec:steriles}

\begin{figure*}[t]
\centering
\includegraphics[width=0.49\textwidth,trim=0 0 812 0,clip]{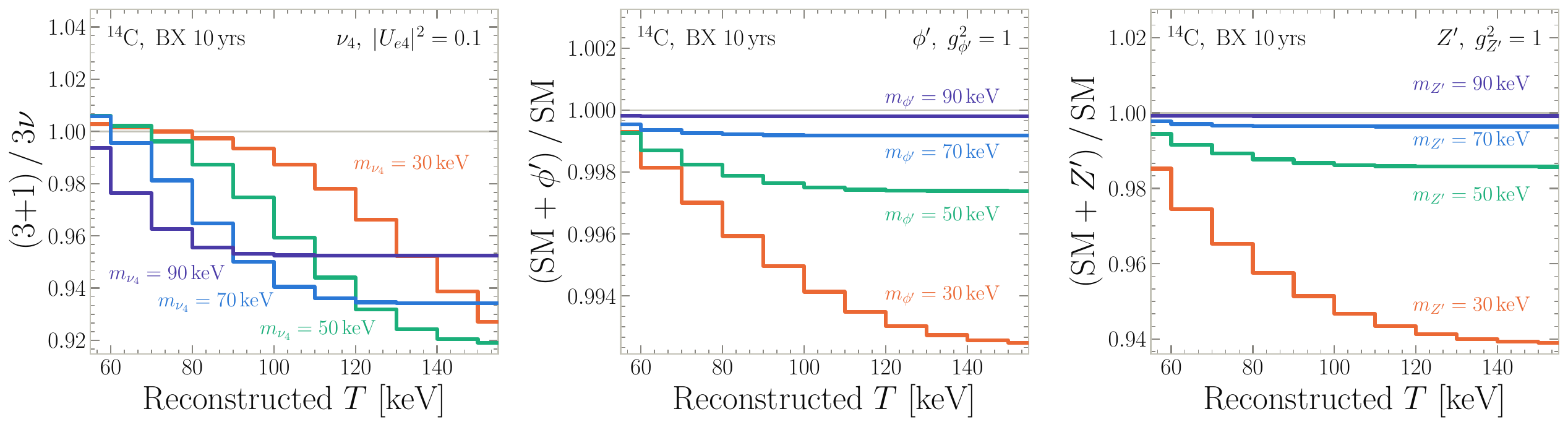}\hfill
\includegraphics[width=0.49\textwidth,trim=0 0 803 0,clip]{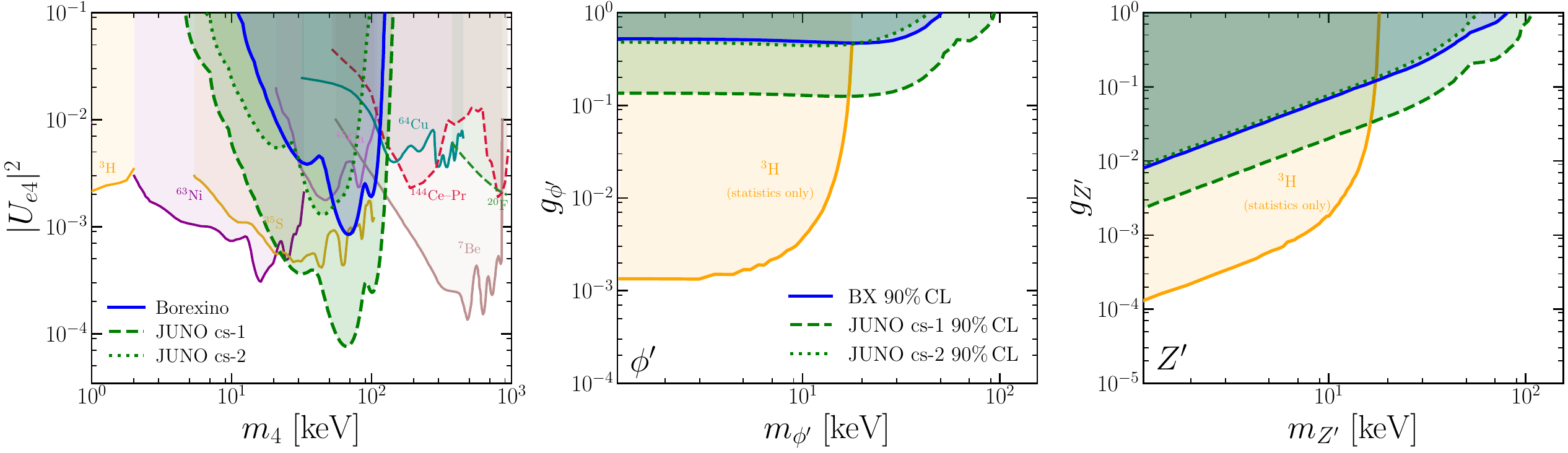}
\caption{%
\textit{Left:} ratio of the \ce{^{14}C} spectrum  in the $3+1$ and the $3\nu$ cases as a
function of reconstructed kinetic energy $T$, for Borexino, $|U_{e4}|^2=0.1$ and
four benchmark masses (labeled next to the corresponding curve). The thin
horizontal line marks unity (no distortion).
\textit{Right:} 90\%\,CL expected sensitivity in the $(m_4,\,|U_{e4}|^2)$ plane
for Borexino (BX, solid blue), JUNO with a 50\,keV threshold (cs-1, dashed
green), and JUNO with a 100\,keV threshold (cs-2, dotted green), compared with
existing constraints from the $\beta$ decay of different isotopes
\cite{Hiddemann:1995ce,Kraus:2012he,Belesev:2013cba,Abdurashitov:2017kka,Calaprice:1983qn,Holzschuh:2000nj,Derbin:1997ut,Holzschuh:1999vy,Schreckenbach:1983cg,Derbin:2018dbu,Galeazzi:2001py}. 
}
\label{fig:sterile}
\end{figure*}

The impact of a sterile neutrino  on the observable \ce{^{14}C} spectrum is
illustrated in the left panel of Fig.~\ref{fig:sterile}, which shows the ratio of the event distributions for  four BSM benchmarks: $m_4 = 30,~50,~70,~90$ \,keV with
$|U_{e4}|^2 = 0.1$ to the  $3\nu$-standard scenario in 
the analysis window $[50, 160]$\,keV.
For $m_4 = 30$\,keV the kink at $T_{\rm kink} = 126$\,keV produces a suppression
of $7.3\%$ in the highest-energy bins, while for $m_4 = 90$\,keV the kink
at $T_{\rm kink} = 66$\,keV induces a  deficit across almost the entire analysis
window. However, the analysis reaches  far below the visible distortion level because the
statistical uncertainty per bin is between $3\times10^{-5}$ and $2\times10^{-4}$ for Borexino, so a per-mille shape
distortion is a large effect in units of the Poisson uncertainty.
For example, at the 90\%\,CL limit of the active-sterile mixing angle, the
distortion for Borexino is $0.31\%$ at $m_4 = 30$\,keV and $0.12\%$ at $m_4 = 90$\,keV.

The right panel of Fig.~\ref{fig:sterile} shows the 90\%\,CL sensitivity contours in the
$(m_4,\,|U_{e4}|^2)$ plane for Borexino (BX) and JUNO with
$T_{\rm thr} = 50$\,keV (cs-1) and $T_{\rm thr} = 100$\,keV (cs-2). For comparison, we also show existing laboratory constraints from different beta decay isotopes \cite{Hiddemann:1995ce,Kraus:2012he,Belesev:2013cba,Abdurashitov:2017kka,Calaprice:1983qn,Holzschuh:2000nj,Derbin:1997ut,Holzschuh:1999vy,Schreckenbach:1983cg,Derbin:2018dbu,Galeazzi:2001py}.

Borexino is sensitive to $m_4 \in [12,\,125]$\,keV and JUNO cs-1 to
$m_4 \in [4.5,\,145]$\,keV, with $|U_{e4}|^2$ limits reaching
$8.5\times10^{-4}$ at $m_4 \simeq 70$\,keV for Borexino and
$7.7\times10^{-5}$ at $m_4 \simeq 67$\,keV for JUNO cs-1.
The sensitivity is driven by the large event sample:
with $\mathcal{O}(10^{10})$ decays a
 per-mille-level distortion in a single bin can contribute significantly to the $\chi^2$.
The normalization nuisance $\alpha$ absorbs an overall rate shift but cannot mimic
the localized kink signature, so the shape sensitivity is preserved as long as
the kink lies inside the analysis window. By contrast, 
the JUNO cs-2 configuration ($T_{\rm thr}=100$\,keV) loses shape sensitivity for
$m_4 \gtrsim 60$\,keV because the sterile kink at
$T_{\rm kink} = Q - m_4$ lies below the analysis window. The finite energy resolution extends the sensitivity slightly beyond this point.
Near the upper edge of the sensitivity range, the limits  depend on where the kink
falls within the fixed $10$\,keV binning. Shifting the assumed endpoint by
$0.48$\,keV changes the limit at $m_4 = 120$\,keV by $14\%$, while leaving the
results below $\sim\!90$\,keV unchanged at the sub-percent level.
A  comparison of JUNO cs-1 and cs-2 illustrates the direct trade-off between threshold and sensitivity
 to larger values of $m_4$.

\subsection{Impact of systematic uncertainties}
\label{sec:syst}

\begin{figure}[t]
\centering
\includegraphics[width=\columnwidth,trim=0 0 800 0,clip]{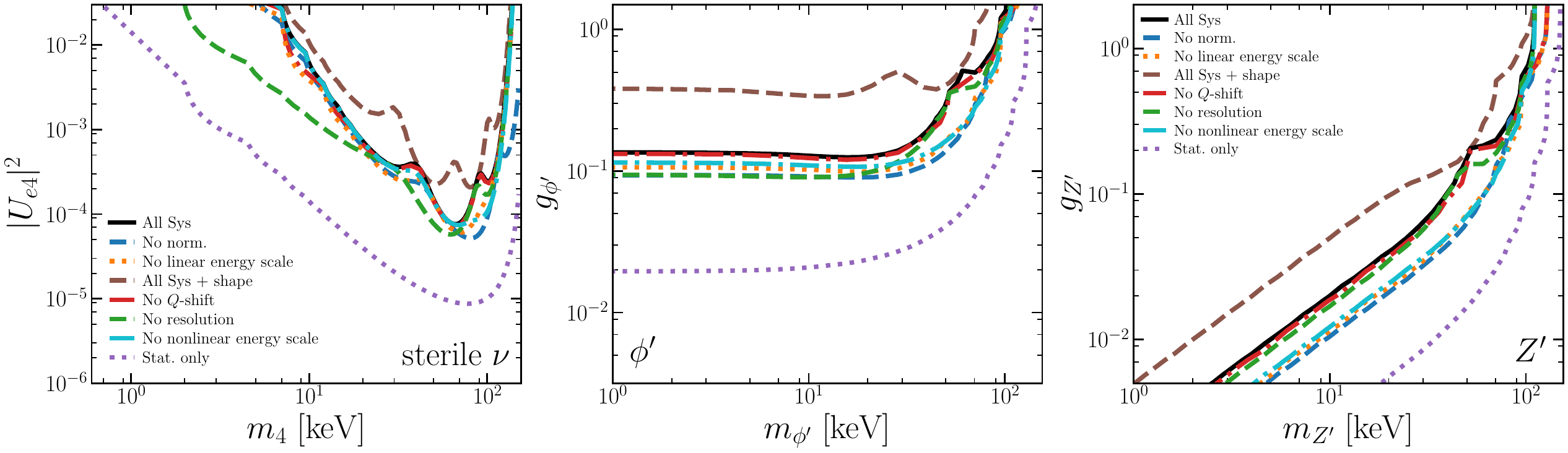}
\caption{%
Impact of each nuisance parameter on the 90\%\,CL sterile-neutrino sensitivity
of JUNO (cs-1, 10\,yr). The solid black curve is the reference fit, in which
the five nuisance parameters of Sec.~\ref{sec:analysis} are profiled over
with the shape-factor slope held fixed at $a_0$. Each colored curve is obtained
by removing a single nuisance parameter: normalization (dashed blue), energy
scale (dotted orange), $Q$-value (dash-dotted red), energy resolution (dashed
green) and nonlinear energy scale (dash-dotted cyan). The dotted purple curve is the statistics-only limit. The brown dashed
curve adds the shape factor as a free parameter, profiled it over with the external prior of
Eq.~\eqref{eq:a_exp}. 
}
\label{fig:sys_JUNO}
\end{figure}

Figure~\ref{fig:sys_JUNO} shows the analysis of Sec.~\ref{sec:syst_a} applied to
the sterile-neutrino contours of JUNO cs-1. Denoting by $\theta^{\,c}_{90}(m_0)$ the bound of
Eq.~\eqref{eq:theta90} obtained with $\chi^2_c$ of Eq.~\eqref{eq:chi2_config},
$R_X$ is defined as in Eq.~\eqref{eq:Ra} with $\sigma_a$ replaced by
$\theta^{\,c}_{90}(m_0)$, i.e.\ as the vertical distance between the solid black curve
and the corresponding colored curve at that mass.

The hierarchy of the systematics depends on the mass. The  $Q$-value has no visible impact, and forcing  $\delta_Q$
to zero strengthens the bound by at most $7\%$, while removing the energy scale gives $R_{\varepsilon_s} = 1.3$ at $m_4 \simeq 22$\,keV and $2.6$ at $92$\,keV.
The energy resolution, whose effect is largest at low $T$ where the spectrum has
the largest curvature, matters at all masses. At $m_4 = 19.6$\,keV removing it  strengthens the bound by $R_{\varepsilon_r} = 1.4$, and by $2.0$ at $49.7$\,keV.
The normalization and the nonlinear energy scale become important as the kink moves towards  the lower edge of the analysis window and
the sterile signal turns into an overall deficit, with $R_\alpha$ growing from
$1.2$ at $m_4 = 19.6$\,keV, where the kink sits well inside the analysis
window, to $5.1$ at $m_4 = 89.8$\,keV, and $R_{\varepsilon_{\rm nl}}$ from $1.02$ to $3.4$. Overall, the priors weaken the contour by
a factor of $8$ to $34$ over $m_4 \in [10, 100]$\,keV.

Finally, we quantify the price of the CVC assumption made in
Sec.~\ref{sec:stat}. Relaxing it, the shape factor becomes
\begin{equation}
\;C^{\rm eff}(E_e) = 1 + (a_0 + \delta_a)\,(E_e-m_e) \,,
\end{equation}

and $\delta_a = a - a_0$ is profiled over together with the five nuisance parameters
above, with the penalty $(\delta_a/\sigma_a^{\rm ext})^2$ added to Eq.~\eqref{eq:chi2}.
The prior width is taken from the most recent measurement of the \ce{^{14}C}
spectral shape~\cite{Singh:2023ybo}, entry Singh et al. (a) of Fig.~\ref{fig:shape}. The resulting contour
is shown as the brown dashed curve in Fig.~\ref{fig:sys_JUNO}.

Unlike the normalization, which only rescales the spectrum, the shape factor
multiplies it by a linear function of the electron energy, and can therefore
absorb part of the energy-dependent distortion induced by the sterile neutrino.
The weakening is strongly mass dependent, reaching $R_a = $$5.5$ at
$m_4 = 102$\,keV. It is, however, not driven by the external prior on $a$, since  with $a$ left free without any prior, the bound changes by at most $4.4\%$ between $m_4 = (19.6-89.8$)\,keV.
As shown in Sec.~\ref{sec:syst_a}, JUNO cs-1 would determine the slope
about fifteen times more precisely than the current measurement, so the brown
curve should be read as representative of what a fit that does not
impose CVC would achieve.

\section{Conclusion}
\label{sec:conclusion}

The intrinsic \ce{^{14}C} decays of organic liquid scintillators limit the
sensitivity of these detectors to neutrinos below $160$\,keV. The same decays,
however, form the largest \ce{^{14}C} sample available anywhere:
$\ord{10^{10}}$ events already recorded by Borexino, and $\ord{10^{12}}$
expected from ten years of JUNO, against the $\ord{10^{7}}$ collected by
dedicated $\beta$-spectrometers. In this work we have  projected the physics sensitivity of this sample.

The first result concerns standard physics. The
$\ce{^{14}C}\to\ce{^{14}N}$ transition is a pure Gamow--Teller decay whose
leading matrix element is suppressed by roughly two orders of magnitude, which
amplifies by the same factor the weak-magnetism contribution to the spectral
shape factor $C(E_e)$. Fitting the slope of the shape factor $a$ to the \ce{^{14}C} spectrum, with the
normalization, linear and nonlinear energy scales, energy resolution and $Q$-value profiled over, we
obtain $\sigma_a = 0.021$\,MeV$^{-1}$ for Borexino and $0.0016$\,MeV$^{-1}$ for
JUNO with a $50$\,keV threshold, a determination at the $5\%$ and $0.4\%$ level and a
factor of $1.1$ and $15$ improvement over the current best measurement. 

Since the Gamow--Teller matrix element  is fixed by the half-life, this would constrain the
weak-magnetism contribution more precisely than the $2.3\%$ with which the  
weak-magnetism matrix element 
 is currently known from the $M1$ width, provided the subleading
matrix elements are known with comparable precision.

This determination is limited by the normalization, the linear and nonlinear energy scales and the energy resolution, which together degrade the $1\sigma$ precision on $a$ by a factor of about forty relative to the statistics-only case
for JUNO. Raising the threshold to $100$\,keV removes this reach: the
remaining spectrum is degenerate with the normalization and energy-scale
nuisance parameters, and the resulting interval is no better than the existing
measurement. The reach on $a$ is therefore set by the analysis threshold as well as the exposure.

The second result concerns new physics. With $a$ fixed by the conserved-vector-current hypothesis, the same
spectrum constrains a keV-scale sterile neutrino mixing with $\nu_e$, which
replaces part of the active flux and produces a kink at $T = Q - m_4$. We
project $|U_{e4}|^2 < 8.5\times10^{-4}$ at $m_4 \simeq~ $$70 $\,keV for Borexino and
$7.7\times10^{-5}$ at $m_4 \simeq 67$\,keV for JUNO, competitive with existing
$\beta$ decay searches in a mass range that tritium endpoint experiments cannot
reach. In the supplementary material we show that the spectrum also constrains
neutrinophilic pseudoscalar and vector mediators radiated off the neutrino line,
with $g_{\phi'} < 0.47$ and $g_{Z'} < 0.14$ at $m_X = 20$\,keV for Borexino. These
bounds are weaker than those from meson and $Z$ decays, which are however
obtained at energies orders of magnitude above the \ce{^{14}C} $Q$-value and
extrapolated down, while the \ce{^{14}C} spectrum probes the coupling directly at
the mass of the emitted particle.

Among the systematic uncertainties, the energy resolution, the linear and nonlinear energy scales and the normalization
matter. The  $Q$-value, at the
precision already achieved by liquid-scintillator calibration campaigns, has no 
measurable effect, whereas improving the calibration of the energy scale and of its non-linearity, as well as the control of the resolution, would improve the constraints. Relaxing the CVC
assumption and fitting $a$ together with the new-physics parameters, using the
current external measurement as a prior, weakens the JUNO cs-1 bounds by a factor of up to $3.6$ for the mediators and up to $5.5$ for the sterile neutrino.

All of this rests on data that already exist or will exist as a by-product of
standard operation, with no dedicated run required. What is missing is access: 
neither collaboration has released 
the calibrated \ce{^{14}C} spectrum below the solar-neutrino
threshold.  
Making it public,
together with the trigger efficiency curve and the energy non-linearity model in
that region, would allow the measurements described here to be carried out with
data already on tape.

\begin{acknowledgments}
JPP is supported by the National Natural Science Foundation of China (12425506 and 12375101) and the Kuan-Cheng Wang Education Foundation.
IMB also acknowledges the National Natural Science Foundation of China Grant No. 12350410499 and the Kuan-Cheng Wang Education Foundation.
During this work, we used Claude Opus 5.5 (Anthropic) to assist with writing code and generating figures. 
Obviously, we take full responsibility for the results.
\end{acknowledgments}

\bibliography{main}

\clearpage
\onecolumngrid
\begin{center}
\textbf{\large Supplementary Material}
\end{center}
\setcounter{equation}{0}        
\renewcommand{\theequation}{S\arabic{equation}}

\section{\ce{^{14}C} pile-up background}
\label{subsec:pileup}

The Asimov data set of Sec.~\ref{sec:stat} includes, besides the single
\ce{^{14}C} decay, the accidental pile-up of two and three $\beta $-decays. We
summarize here how this background is obtained. Since it relies only on the
measured single rate and on the trigger window, and not on any
detector-level simulation, it should be read as an upper bound on the
pile-up contamination before any dedicated rejection.

\ce{^{14}C} decays are uncorrelated in time, so within a live-time interval
they form a Poisson process of rate $f_1$. An $n$-fold pile-up event consists of 
$n$ independent decays  whose reconstructed times fall within the same coincidence window $\Delta t$, and which the detector electronics records as a single
event with reconstruction efficiency $\varepsilon$. The corresponding
accidental-coincidence frequency is~\cite{Chen:2023xhj}
\begin{equation}
f_n \;=\; \frac{f_1^{\,n}\,\Delta t^{\,n-1}}{(n-1)!}\;
e^{-f_1 \Delta t}\,\varepsilon\,,
\qquad n \geq 2\,,
\label{eq:fn}
\end{equation}
which for $f_1\Delta t \ll 1$, as is the case for both detectors considered
here, reduces to
\begin{equation}
f_2 \simeq f_1^2\,\Delta t\,\varepsilon\,,
\qquad
f_3 \simeq \tfrac{1}{2}\,f_1^3\,\Delta t^2\,\varepsilon\,.
\label{eq:fn-approx}
\end{equation}
Each additional order is thus suppressed by one power of $f_1\Delta t$. We set
$\varepsilon = 1$ throughout, following Ref.~\cite{Chen:2023xhj}, which is the
conservative choice in the absence of a detector simulation.

An $n$-fold event deposits the sum of $n$ independent decay energies, so its
normalized deposited-energy distribution is the $(n{-}1)$-fold
self-convolution of the single-decay spectrum normalized to unity,
$p_1(T) = \Gamma_{\rm SM}^{-1}\,d\Gamma_{\rm SM}/dE_e$, with $d\Gamma_{\rm SM}/dE_e$
from Eq.~\eqref{eq:SM_exact},
\begin{equation}
p_n(T) \;=\;
\underbrace{\left(p_1 * p_1 * \cdots * p_1\right)}_{n \ \text{factors}}(T)\,,
\qquad \int_0^\infty p_n(T)\,dT = 1\,,
\label{eq:conv}
\end{equation}
and the rate density entering the fit is $f_n\,p_n(T)$, smeared with the same
detector response applied to the single-decay spectrum. 
Because each electron has kinetic energy at most $Q$, the summed kinetic energy of an 
 $n$-fold event extends up to $nQ$.
The pile-up template is evaluated once 
and held fixed
during the fit; its normalization can vary only through the global nuisance
$\alpha$, which is shared with the single-decay signal, implementing the
assumption that both carry the same rate uncertainty.

\begin{figure}[htb]
\centering
\begin{subfigure}[t]{0.48\textwidth}
\centering
\includegraphics[width=\textwidth]{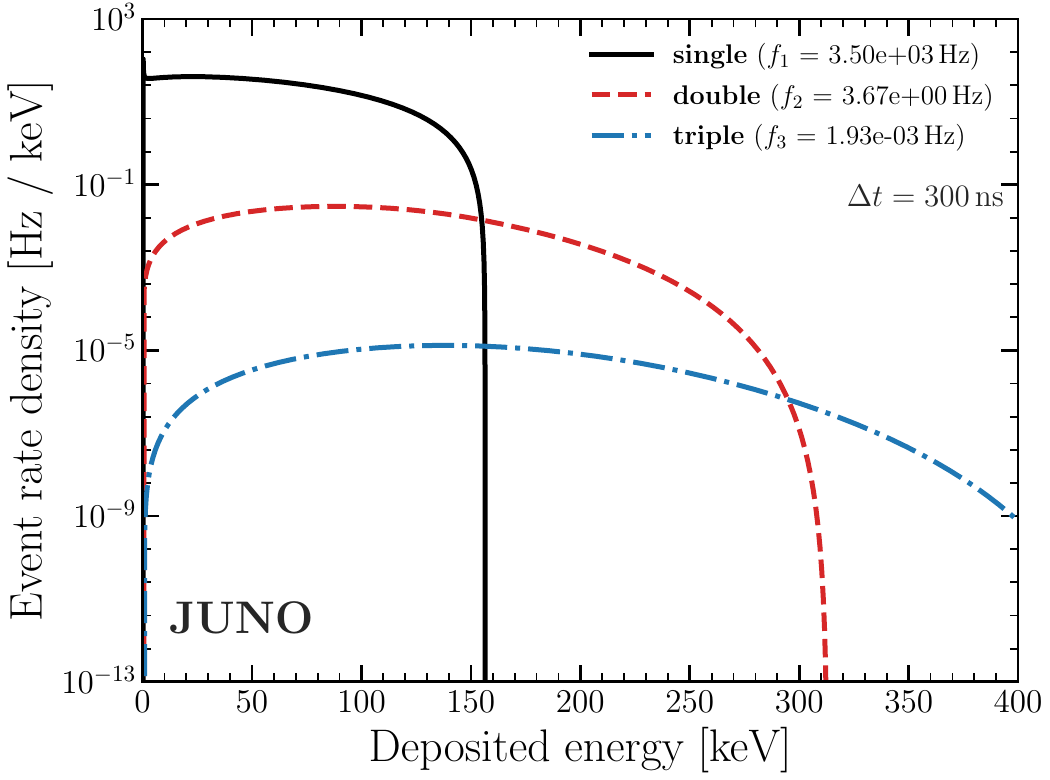}
\caption{JUNO, $f_1 = $$3500$\,Hz, $\Delta t = 300$\,ns.}
\label{fig:pileup-juno}
\end{subfigure}
\hfill
\begin{subfigure}[t]{0.48\textwidth}
\centering
\includegraphics[width=\textwidth]{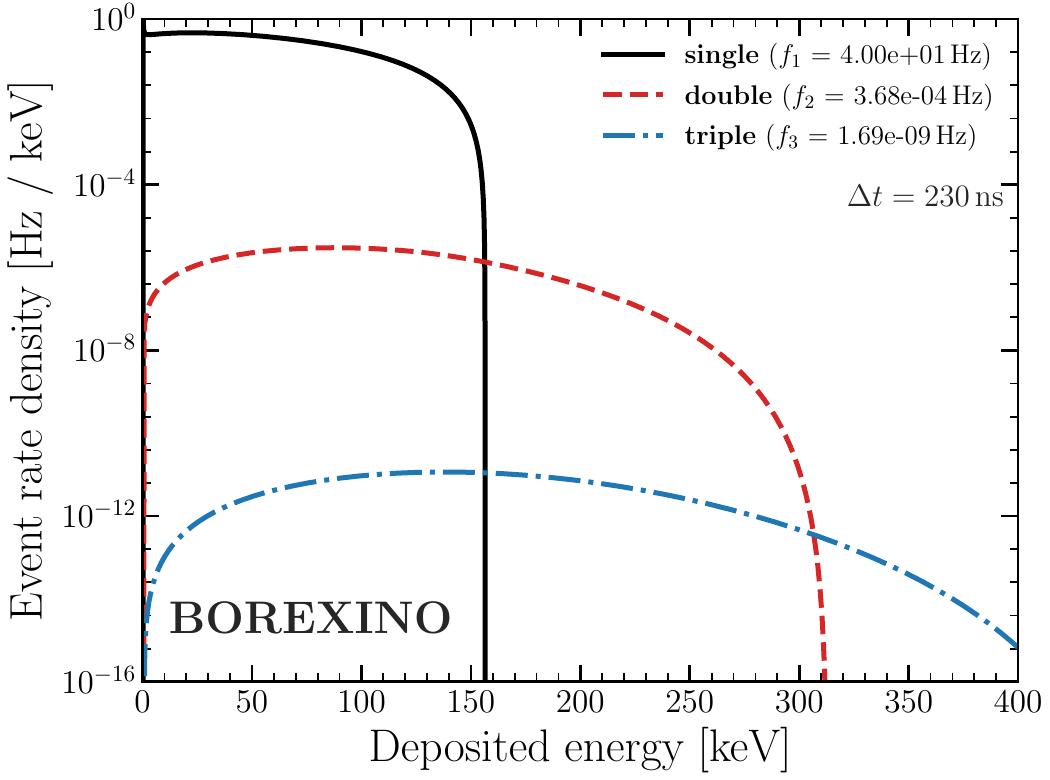}
\caption{Borexino, $f_1 = 40$\,Hz, $\Delta t = 230$\,ns.}
\label{fig:pileup-bx}
\end{subfigure}
\caption{Deposited-energy rate density $f_n\,p_n(T)$ of
Eq.~\eqref{eq:conv} for single ($n=1$), double ($n=2$) and triple ($n=3$)
\ce{^{14}C} events, before detector effects (energy non-linearity,
non-uniformity and resolution) have been considered. The frequencies quoted in each legend follow
from Eq.~\eqref{eq:fn} evaluated at the corresponding $\Delta t$.}
\label{fig:pileup}
\end{figure}

Both $f_1$ and $\Delta t$ are experiment-specific inputs. We use
$f_1 = 40$\,Hz and $\Delta t = 230$\,ns for Borexino~\cite{Borexino:2015qij,Mosteiro:2014kuj}, and
$f_1 = 3500$\,Hz and $\Delta t = 300$\,ns for JUNO~\cite{Fang:2019lej}. The resulting spectra are
shown in Fig.~\ref{fig:pileup}: the vertical spacing between consecutive
orders follows Eq.~\eqref{eq:fn-approx}, about three orders of magnitude per
step for JUNO ($f_1\Delta t \simeq 10^{-3}$) and about five for Borexino
($f_1\Delta t \simeq 10^{-5}$).

The relevance of this background for the sensitivities of
Secs.~\ref{sec:results_shape} and \ref{sec:bsm} is controlled by the analysis threshold. For
$T_{\rm thr} = 50$\,keV (Borexino and JUNO cs-1) the double and triple rate
densities remain orders of magnitude below the single-decay one over
essentially the whole analysis window, and the 90\%\,CL contours are
insensitive to the pile-up assumption. Even varying $\Delta t$ between $300$ and
$1000$\,ns, or removing the pile-up altogether, shifts the expected constraints by a
negligible amount. For $T_{\rm thr} = 100$\,keV (JUNO cs-2) only the higher energy
part of the single-decay spectrum is retained, where the single rate is
falling steeply while the double pile-up is not, so the pile-up fraction grows with energy, up to $2\%$ in the last bin ($6.6\%$ for $\Delta t = 1000$\,ns). 
Relative to the nominal pile-up treatment, using $\Delta t = 1000$\,ns, changes $\sigma_a$ by $-16\%$, as the additional events add statistics in the fit window, while omitting pile-up changes it by $+7\%$. The quoted cs-2 limits should be
understood as carrying this additional dependence.

Equations~\eqref{eq:fn}--\eqref{eq:conv} constrain the rate and the
deposited-energy shape only. They carry no information on the spatial
separation of the $n$ vertices or on the time structure of the individual
photomultiplier hits within the coincidence window, which are precisely the
observables exploited in Ref.~\cite{Chen:2023xhj} to reject more than $99\%$
of the double pile-up while retaining $\gtrsim 40\%$ of the signal. Our
treatment  includes the full, unrejected pile-up rate, and a
realistic rejection efficiency, which would require a hit-pattern-level
analysis, would change the cs-2 reach by a comparable amount. We do not
include the $pp$ solar-neutrino elastic-scattering background, which occupies
the same energy region but is comparable to
the triple pile-up rate~\cite{Chen:2023xhj}.

\section{New physics in beta decays}
\label{sec:mediators}
\begin{figure*}[t]
\centering
\includegraphics[width=\textwidth]{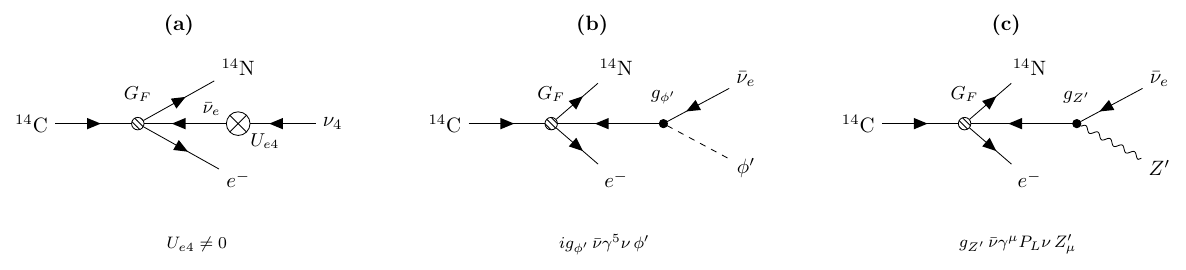}
\caption{%
New particle production mechanisms in $\beta$-decay
considered in this work.
\textit{Left:} standard $\beta$-decay with the outgoing $\bar\nu_e$ containing a
heavy $\nu_4$ (mixing $U_{e4}$), producing a kink at
$T_{\rm kink} = Q - m_4$.
\textit{Center:} four-body emission of a pseudoscalar $\phi'$ off the neutrino
line via $i g_{\phi'}\bar\nu\gamma^5\nu\phi'$.
\textit{Right:} four-body emission of a vector $Z'$ via
$g_{Z'}\bar\nu\gamma^\mu P_L\nu Z'_\mu$.
}
\label{fig:diagrams}
\end{figure*}

In the main text we focused on a keV-sterile neutrino  produced through mixing in $\beta$-decay. Here we consider the case of neutrinophilic mediators,  see Fig.~\ref{fig:diagrams}. 
A sterile neutrino modifies the
spectrum through mixing, replacing part of the active flux, whereas a neutrinophilic
mediator opens an additional emission channel. We consider two representative cases, a pseudoscalar $\phi'$ and a vector $Z'$. In either case, a light boson $X$ is radiated off the neutrino line, turning the decay into the four-body process
\begin{equation}
\ce{^{14}C} \to \ce{^{14}N} + e^- + \bar\nu_e + X\,,
\qquad m_X < Q\,.
\end{equation}
As we restrict ourselves to the emission of the new particles on-shell, all three scenarios are kinematically
bounded by the $Q$-value of the decay, limiting the mass of the new particle to $m_X \lesssim Q = 156$\,keV. However, as discussed in the main text, the finite energy resolution of the experiments can extend the mass range.

The pseudoscalar $\phi'$ may be identified with a singlet
majoron, the Goldstone boson of spontaneously broken lepton
number~\cite{Chikashige:1980ui,Gelmini:1980re,Schechter:1981cv}, or with a
generic axion-like particle coupled to the neutrino
sector~\cite{Berryman:2018ogk}. A neutrinophilic vector boson $Z'$ requires more
care. Since $\nu_L$ and $e_L$ belong to the same $SU(2)_L$ doublet, no simple
$U(1)$ acting on lepton number couples to neutrinos without coupling to
charged leptons as well. Neutrinophilic couplings instead arise either by
charging only the right-handed singlets $N_R$ under the new gauge group, the
light states inheriting the coupling through active-sterile mixing, or from
the effective operator
\begin{equation}
\frac{1}{\Lambda^2}\,(\bar{L}\tilde{H})\gamma^\mu(\tilde{H}^\dagger L)\,Z'_\mu\,,
\end{equation}
which after electroweak symmetry breaking generates a coupling to $\nu_L$ only
\cite{Farzan:2015doa,Farzan:2016wym,Berryman:2022hds}. 
Scalar and pseudoscalar couplings, and likewise vector and axial-vector couplings, do not constitute independent cases. In all
four scenarios the boson is radiated off the internal neutrino line, so the
amplitude carries the universal structure
\begin{equation}
\mathcal{M} \;\propto\;
\bar{u}_\nu(p_\nu)\,\Gamma_X\,
\frac{\slashed{q} + m_\nu}{q^2 - m_\nu^2}\,
\gamma^\mu P_L\,,
\,\, q \equiv p_\nu + k_X\,,
\label{eq:universal}
\end{equation}
where $\gamma^\mu P_L$ originates from the weak vertex, $\Gamma_X$ parametrizes the new
vertex, and $k_X$ is the momentum of the new boson. 
After a short calculation, we obtain for scalar and pseudoscalar mediators vertex $\Gamma_0$, and for vector and axial-vector couplings we obtain the vertex $\Gamma_1$ as 
\begin{align}
\Gamma_0 = g_S + i g_P\gamma^5 :&\,
\big[(g_S - i g_P)\,\slashed{q} \nonumber \\ &\ + (g_S + i g_P)\,m_\nu\big]\,\gamma^\mu P_L\,,
\label{eq:spin0}\\[2pt]
\Gamma_1 = \gamma^\alpha (g_V + g_A\gamma^5) :&\,
\gamma^\alpha\big[(g_V - g_A)\,\slashed{q} \nonumber \\ &\ + (g_V + g_A)\,m_\nu\big]\,
\gamma^\mu P_L\,.
\label{eq:spin1}
\end{align}
In both cases the chirality-preserving part of the amplitude is proportional to a single
combination of couplings, $g_S - i g_P$ and $g_V - g_A$ respectively, while the
orthogonal combination enters only through the mass insertion. Interference
between the two requires a further chirality flip from the spin sum
$\sum_s u_\nu \bar{u}_\nu = \slashed{p}_\nu + m_\nu$, and is  suppressed by terms
$\ord{m_\nu^2/Q^2} \lesssim 10^{-11}$.
Therefore, a pure scalar and a pure pseudoscalar coupling give
$|g_S - i g_P|^2 = g_S^2$ and $g_P^2$ respectively. Hence, the resulting $\beta$ decay spectra are
identical, and the limits derived below for $g_{\phi'}$ apply in the same way to a
neutrinophilic scalar. 
Likewise, pure vector and pure axial-vector couplings yield the same rate 
since only $|g_V - g_A|^2$  enters. 
For a  chiral benchmark coupling, $g_V=-g_A=g_{Z'}/2$, we get $g_V-g_A=g_{Z'}$.
As the
$\beta$-spectrum  is blind to the parity of the emitted boson, the two benchmark scenarios
discussed here cover all possible Lorentz structures of the new mediators.

We  treat the decay rate with the exact phase space derived in the  Supplementary Material of
Ref.~\cite{Arcadi:2018xdd}, integrated analytically over the neutrino
momenta. Because the transition is pure GT (Sec.~\ref{sec:c14decay}), the vector and
vector-axial pieces of the hadronic tensor vanish identically, and the
four-body rate is governed by a single axial structure function $W_A$, which
enters the differential rate in the combination $g_A^2\,m_\mathcal{A}\,W_A$
after angular integration over the neutrino and boson momenta. Here
$m_\mathcal{A}$ is the parent mass and
$W_A = W_V\big|_{m_\mathcal{B}\to -m_\mathcal{B}}$, with $m_\mathcal{B}$ the
mass of the daughter nucleus. The sign flip of the structure function corresponds to the implementation of the axial hadronic
current (see Sec.~\ref{sec:details_xsec}). Unlike in the sterile case, the new mediator opens an
additional decay channel and distorts the spectrum across the full energy
range, so that a free normalization can partially absorb the effect and the
sensitivity is driven by the spectral shape alone.

\subsection{New neutrinophilic pseudoscalar \texorpdfstring{$\phi'$}{phi}}
\label{sec:phi}
We assume that 
the pseudoscalar $\phi'$ interacts with neutrinos via
\begin{equation}
\mathcal{L}_{\phi'} = i\, g_{\phi'}\,\bar\nu\,\gamma^5\,\nu\,\phi'\,~.
\end{equation}
Since
$\phi'$ couples to the pseudoscalar neutrino current and is radiated from the neutrino line, the hadronic matrix element
retains the SM structure $g_A^2 m_{\mathcal{A}} W_A$, and 
the rate exhibits a mild collinear logarithmic enhancement as $m_{\phi'}\to 0$, regulated physically by the neutrino mass
The spectral endpoint is shifted to
$Q - m_{\phi'}$. This case corresponds to Model~A of
Ref.~\cite{Arcadi:2018xdd}; the differential rate is given in
Eq.~\eqref{eq:integrand_phi} of Sec.~\ref{sec:details_xsec}.

Existing constraints on the coupling of $\phi'$ to electron neutrinos $g_{\phi'}\equiv g_{ee}$ 
come from
light meson decays $K,\pi\to e\nu\phi'$, which give
$g_{ee}\lesssim 4.4\times10^{-5}$ nearly independently of $m_{\phi'}$, and from
$Z$ and $\tau$ decays and collider
searches~\cite{Berryman:2018ogk,Brdar:2020nbj,deGouvea:2019qaz,Dev:2024ygx,Arcadi:2018xdd}.
For a lepton-number-violating coupling, majoron-emitting neutrinoless
double-beta decay constrains  $g_{ee}\lesssim 10^{-4}$--$10^{-5}$ below the
$Q$-value of the
process~\cite{Brune:2018sab,Blum:2018ljv,GERDA:2022ffe,deVries:2025hqa}, with
related bounds from two-neutrino double-beta
decay~\cite{Deppisch:2020sqh,Boudjema:2025okq}. We note that these assume a
genuine majoron, so the coupling comparison is valid but the model
interpretation differs from our generic pseudoscalar. 
Astrophysical probes like   the energy loss and neutrino propagation in a supernova  like SN~1987A
\cite{Kolb:1987qy,Shalgar:2019rqe,Chang:2022aas}
and the scattering of high-energy neutrinos on the cosmic neutrino
background~\cite{Kelly:2018tyg,Bustamante:2020mep,Carpio:2021jhu,Machado:2025ltu}
constrain $g_{ee}$ at the $10^{-3}$--$10^{-2}$ level, although the supernova
core bounds apply only in the free-streaming regime and are lifted for
$g_{ee}\gtrsim10^{-5}$, where the mediator is trapped and decays back into
neutrinos~\cite{Arcadi:2018xdd}. Cosmologically, 
the mediator contributes to
$N_\text{eff}$~\cite{Blinov:2019gcj,Sabti:2019mhn,Grohs:2020xxd,Huang:2021dba}
and delays neutrino free-streaming, which 
shifts the CMB acoustic peaks and the
BAO phase and constrains the effective coupling
$G_X=g_{\phi'}^2/m_{\phi'}^2$~\cite{Bashinsky:2003tk,Hannestad:2004qu,Bell:2005dr,Cyr-Racine:2013jua,Lancaster:2017ksf,Oldengott:2017fhy,Archidiacono:2013dua,Kreisch:2019yzn,RoyChoudhury:2020dmd,Escudero:2019gvw,Lyu:2020lps,Berryman:2022hds,Poudou:2025qcx,Whitford:2025dmq}.
In the future, KATRIN can probe pseudoscalar emission in
tritium decay~\cite{Lauer:2024whe,Arcadi:2018xdd,Chung:2026wqd}.

\subsection{New neutrinophilic vector \texorpdfstring{$Z'$}{Zprime}}
\label{sec:Zprime}

The vector boson couples to the left-handed neutrino current via
\begin{equation}
\mathcal{L}_{Z'} = g_{Z'}\,\bar\nu\,\gamma^\mu P_L\,\nu\,Z'_\mu\,.
\end{equation}
This current is not conserved for $m_{Z'}\neq 0$, so emission of the
longitudinal polarization mode is enhanced by $(E_{Z'}/m_{Z'})^2$, a generic
feature of light vectors coupled to non-conserved
currents~\cite{Dror:2017ehi,Dror:2017nsg}. The differential rate follows from
the pseudoscalar one when including the longitudinal multiplicative factor
[Eq.~\eqref{eq:integrand_C}, Model~C of Ref.~\cite{Arcadi:2018xdd}],
\begin{equation}
\frac{d^2\Gamma_{Z'}}{dE_e\,dM_{12}^2}
= \frac{M_{12}^2 + 2\,m_{Z'}^2}{m_{Z'}^2}\,
\left.\frac{d^2\Gamma_{\phi'}}{dE_e\,dM_{12}^2}\right|_{m_{\phi'}\to m_{Z'}}\,,
\label{eq:decay_mediator}
\end{equation}
so that $\Gamma_{Z'}\propto 1/m_{Z'}^2$ diverges in the soft limit, in contrast
to the  
milder logarithmic enhancement of the pseudoscalar rate. Physically the emitted spectrum is concentrated at
low electron energies. This $1/m_{Z'}^2$ growth signals the
non-renormalizability of the effective Lagrangian, whose cutoff scale
$\Lambda \sim m_{Z'}/g_{Z'}$ marks the onset of model-dependent UV
completion~\cite{Dror:2017ehi,Dror:2017nsg}; we assume that $\Lambda$ lies above
the energies probed here, $\Lambda \gtrsim Q$, this is only marginally satisfied for the bounds at low masses obtained below (Sec.~\ref{sec:med}). As emphasized in Ref.~\cite{Arcadi:2018xdd}, a
low-energy measurement thus supplies information genuinely distinct from
extrapolated high-energy limits.

The same longitudinal 
enhancement applies to every emission process, so
that $W\to e\nu Z'$ and $K,\pi\to e\nu Z'$ give 
bounds scaling linearly with the
mediator mass, $g_{Z'}\lesssim\mathcal{O}(10^{-7})\,(m_{Z'}/\text{keV})$,
while $Z\to\nu\nu Z'$ depends only 
logarithmically on $m_{Z'}$ and yields
$g_{Z'}\lesssim3\times10^{-2}$~\cite{Dror:2017ehi,Dror:2017nsg,Berryman:2018ogk,Brdar:2020nbj,Bauer:2018onh,Dev:2024ygx,Arcadi:2018xdd}.
The cosmological bounds are stronger compared to the   pseudoscalar case due to the larger
number of degrees of freedom of a vector boson.  The inverse 
decay $\nu\nu\to Z'$ equilibrates the
vector boson before BBN unless
$g_{Z'}\lesssim2.2\times10^{-7}\,(\text{keV}/m_{Z'})$~\cite{Blinov:2019gcj,Sabti:2019mhn,Grohs:2020xxd,Arcadi:2018xdd},
and the CMB constrains the induced self-interaction 
through the free-streaming
length~\cite{Archidiacono:2013dua,Kreisch:2019yzn,Escudero:2019gzq,Escudero:2019gvw,Poudou:2025qcx,Whitford:2025dmq}.
Astrophysical limits at the $g_{Z'}\sim 10^{-3}$--$10^{-2}$ level 
follow from SN~1987A
neutrino propagation~\cite{Kolb:1987qy,Shalgar:2019rqe} and from the
high-energy neutrino flux observed by
IceCube~\cite{Kelly:2018tyg,Bustamante:2020mep,Araki:2015mya,Carpio:2021jhu,Machado:2025ltu}.

\subsection{Results}
\label{sec:med}

\begin{figure*}[t]
\centering
\includegraphics[width=0.66\textwidth,trim=400 0 0 0,clip]{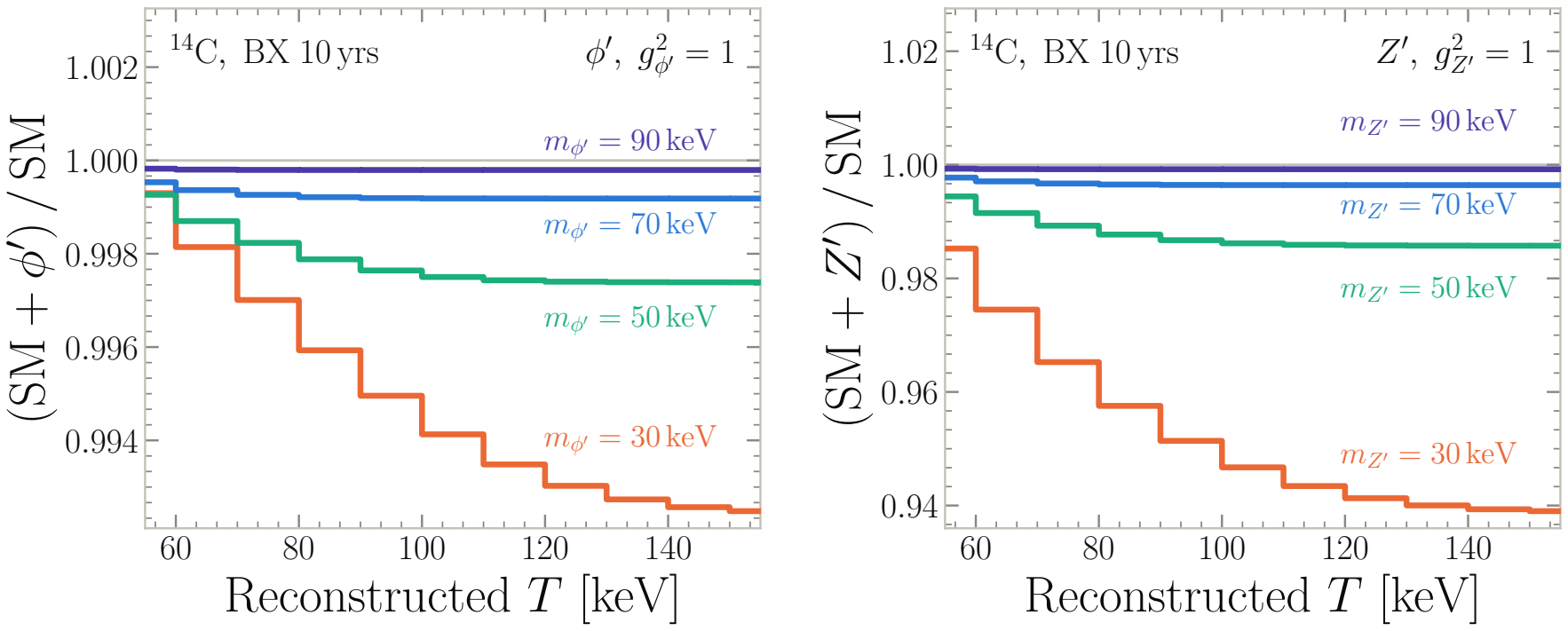}
\caption{%
Ratio of the spectrum with mediator emission to the SM \ce{^{14}C} spectrum as a
function of reconstructed kinetic energy $T$, for Borexino, $g_X^2=1$ and four
benchmark masses (labeled next to the corresponding curve).
\textit{Left:} pseudoscalar mediator $\phi'$.
\textit{Right:} vector mediator $Z'$.}
\label{fig:med_ratio}
\end{figure*}

\begin{figure*}[t]
\centering
\includegraphics[width=0.66\textwidth,trim=412 0 0 0,clip]{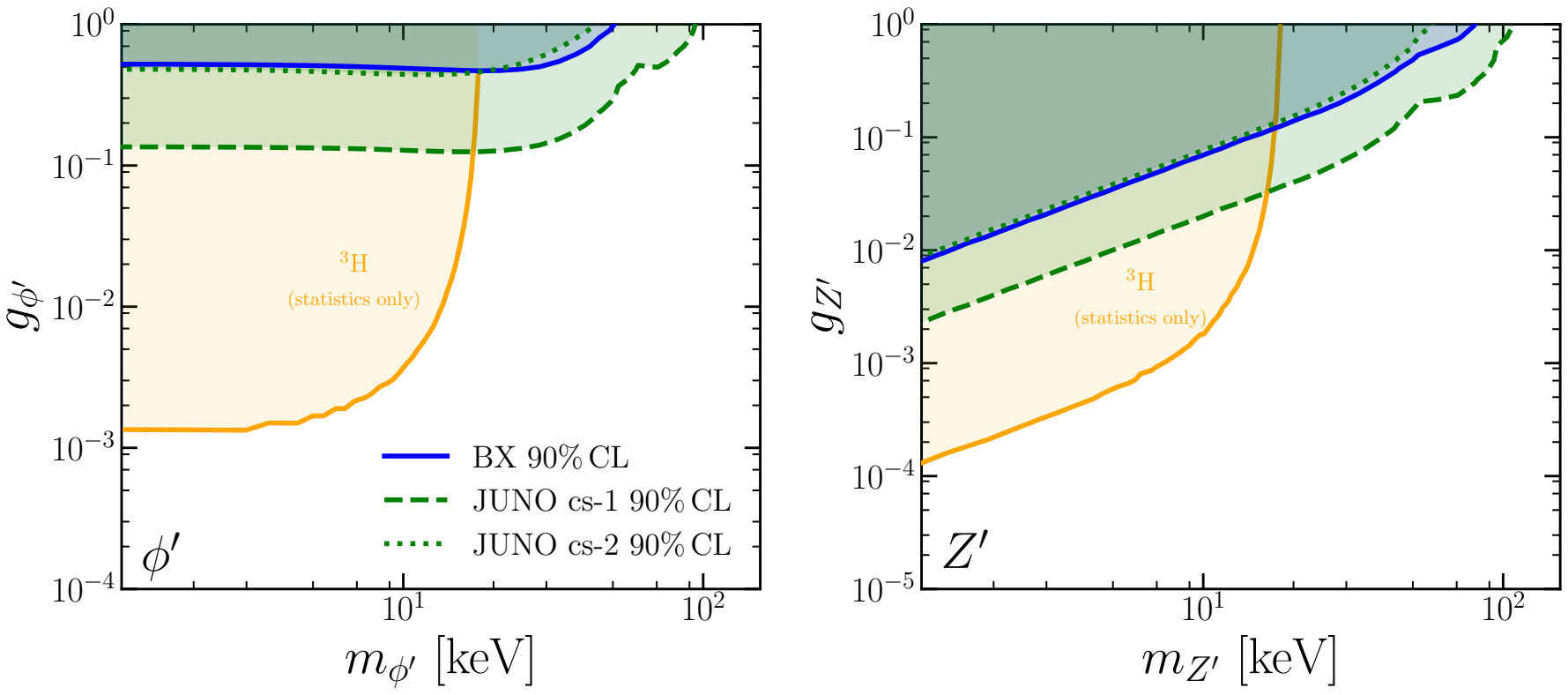}
\caption{%
90\%\,CL expected sensitivity for Borexino (BX), JUNO cs-1 and JUNO cs-2, as
indicated in the legend, compared with the expected tritium constraints of
Ref.~\cite{Arcadi:2018xdd} assuming only statistical uncertainty on the rate.
\textit{Left:} pseudoscalar mediator $\phi'$, coupling $g_{\phi'}$ vs.\ mass
$m_{\phi'}$. \textit{Right:} vector mediator $Z'$, coupling $g_{Z'}$ vs.\ mass
$m_{Z'}$.}
\label{fig:med_sens}
\end{figure*}

We follow the analysis detailed in Sec.~\ref{sec:analysis} to obtain expected constraints on new mediators.
Figure~\ref{fig:med_ratio} shows the effect of neutrinophilic mediators on the $\ce{^{14}C}$ spectrum as the ratio of the BSM and SM spectra as a function of reconstructed kinetic energy $T$, for $g_X=1$ and mediator masses between $30$ and $90$\,keV.
Lighter mediators produce a larger suppression than heavier mediators, especially at larger reconstructed energy.
Moreover, the reduction is generally stronger for a new vector mediator compared to a new pseudoscalar mediator. This behavior is also apparent in the expected sensitivities for Borexino and JUNO shown in Fig.~\ref{fig:med_sens}. At a fixed mediator mass, the projected vector-coupling limit is stronger than the pseudoscalar-coupling limit:
\begin{equation}
g_{Z'}^\text{90\%\,CL}(Z') \;<\; g_{\phi'}^\text{90\%\,CL}(\phi')~.
\end{equation}
  For example, at $m_X = 20$\,keV the Borexino bound is
$g_{\phi'} < 0.47$ for $\phi'$ versus
$g_{Z'} < 0.14$ for $Z'$.
The hierarchy widens rapidly toward small mass: the ratio
$g_{\phi'}/g_{Z'}$ is $2.1$ at $m_X = 70$\,keV, $3.4$ at $20$\,keV, and $74$ at
$m_X=1$\,keV. 
We note that at $m_{Z'} = 20$\,keV the bound on the coupling corresponds to a cutoff $\Lambda \approx 140$\,keV which is slightly below $Q$, so the effective description is marginally violated.

The main distinction between the two types of
mediators is the low-mass behavior of the
total rates. Integrating the exact phase-space
integrands (see Sec.~\ref{sec:details_xsec}) gives:
\begin{align}
\frac{\Gamma_{\phi'}(g=1)}{\Gamma_\text{SM}} &\simeq
-0.0190\,\ln\!\left(\frac{m_{\phi'}}{\text{keV}}\right) + 0.0676
\, (m_{\phi'} \lesssim 0.1\,\text{keV}), \label{eq:ratioA}\\
\frac{\Gamma_{Z'}(g=1)}{\Gamma_\text{SM}} &\;\to\;
\frac{79.9\,\text{keV}^2}{m_{Z'}^2}
\quad (m_{Z'} \to 0). \label{eq:ratioC}
\end{align}
The pseudoscalar rate grows logarithmically rather than approaching a constant.
The logarithm arises from the collinear divergence due to the emission of a nearly massless
neutrino \cite{Arcadi:2018xdd}, regulated by the neutrino mass, therefore replacing
$m_{\phi'}$ by $m_\nu$ as the infrared cutoff reproduces the same coefficient,
and for $m_\nu = 0.05$\,eV the ratio saturates at $0.26$.
The physical origin of the $1/m_{Z'}^2$ divergence is
the longitudinal polarization of the massive vector
boson \cite{Arcadi:2018xdd}. The polarization vector
of the longitudinal mode of a massive $Z'$ with 
four-momentum $k$ approaches 
$k^\mu/m_{Z'}$ for $E_{Z'}\gg m_{Z'}$,
and when this term is contracted with the neutrino vector current $\bar\nu\gamma^\mu P_L\nu$,
the amplitude acquires a factor $E_{Z'}/m_{Z'}$.  Squaring this term leads to the
$1/m_{Z'}^2$
enhancement in Eq.~\eqref{eq:ratioC} and in the integrand factor
$(M_{12}^2 + 2m_{Z'}^2)/m_{Z'}^2$ in Eq.~\eqref{eq:integrand_C}.
The contrast between the two mediators is therefore logarithmic versus
power-law enhancement in the soft limit explaining the  change of
$g_{\phi'}/g_{Z'}$ from $74$ to $2$ across the mass range.
The sensitivity drops for mediator masses above $m_X \simeq Q - T_{\rm thr}$, that is above 
$106$\,keV for Borexino and JUNO cs-1 and $56$\,keV for JUNO cs-2, although the finite energy resolution extends the sensitivity somewhat beyond this mass.

Existing limits on both mediators are several orders of magnitude stronger in coupling than our projections, but they are not directly comparable. Bounds from
 $K,\pi\to e\nu X$, from $Z$ and $\tau$ decays
and from colliders
are obtained at energies far above the \ce{^{14}C} $Q$-value and
extrapolated down to the keV range under the assumption that the effective
description remains valid. For the vector case, the extrapolation carries the
full longitudinal enhancement, and the cutoff $\Lambda \sim m_{Z'}/g_{Z'}$ of
the effective Lagrangian lies within the range being extrapolated across. The
cosmological bounds are stronger still but depend on the thermal history, and
the supernova bounds are lifted in the trapping regime. The \ce{^{14}C} spectrum constrains the coupling directly at the mass of the emitted particle, with no
extrapolation and no cosmological input, and does so up to
$m_X \simeq Q - T_{\rm thr}$, about a factor of 6 above what tritium
endpoint experiments can reach. Our projections are  therefore 
complementary to existing limits.

\subsection{Impact of systematic uncertainties}
\label{sec:med_syst}

\begin{figure*}[t]
\centering
\includegraphics[width=0.66\textwidth,trim=410 0 0 0,clip]{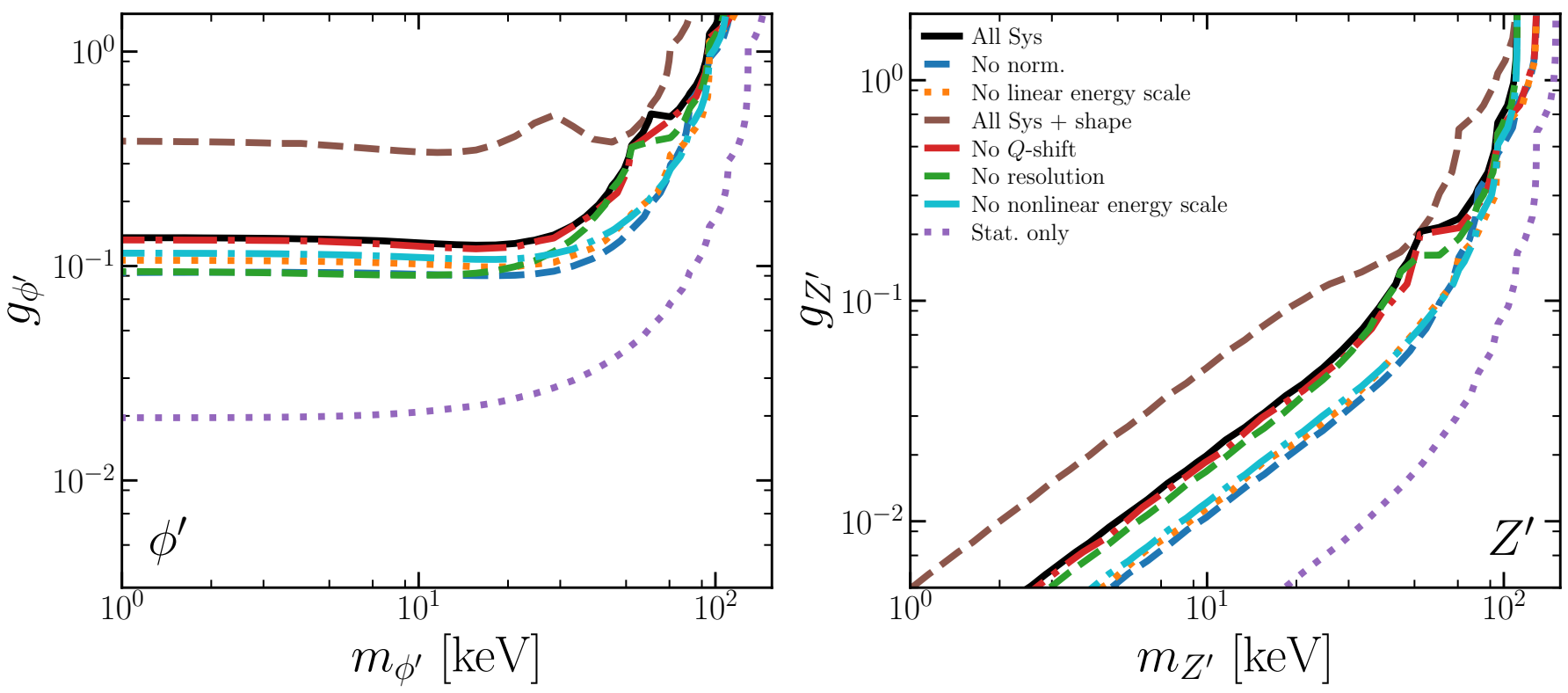}
\caption{%
Same as Fig.~\ref{fig:sys_JUNO} for the mediators at JUNO cs-1.
\textit{Left:} pseudoscalar mediator $\phi'$. \textit{Right:} vector mediator
$Z'$. }
\label{fig:sys_med}
\end{figure*}

The impact of the nuisance parameters on the mediator bounds, quantified as in
Sec.~\ref{sec:syst} with $\theta \to g_X$, is shown in Fig.~\ref{fig:sys_med}.
As for the slope and the sterile neutrino, the  $Q$-value
has no visible impact ($R_{\delta_Q} \le 1.1$ at $m_X \simeq 21$ and $52$\,keV), while the linear energy scale gives $R_{\varepsilon_s} = 1.3$ and $2.1$ for $\phi'$ and $1.8$ and $2.6$ for $Z'$ at these two masses, and the nonlinear energy scale $R_{\varepsilon_{\rm nl}} = 1.2$ and $2.1$ for $\phi'$ and $1.6$ and $2.7$ for $Z'$. Removing the energy resolution strengthens the bounds by
an amount that is smaller than in the sterile case but systematic across the
whole mass range, $R_{\varepsilon_r} = 1.28$ at $m_{\phi'} \simeq 21$\,keV and at
most $1.45$ over the scanned range. The normalization matters most where the
mediator signal degenerates into a rate effect, 
reaching $R_\alpha = 2.8$ for $\phi'$ ($m_X \simeq 110$\,keV) and $3.0$ for $Z'$ ($m_X \simeq 52$\,keV). Overall, the priors
weaken the contours by a factor of five to ten over $m_X \in [10^{-6}, \sim\!100]$\,keV. Relaxing the CVC
assumption with the external prior on $a$ weakens the bounds nearly uniformly,
$R_a \simeq 2.8$ ($\phi'$) and $2.5$ ($Z'$) from $m_X \sim 1$\,keV up to $\sim\!$$10$\,keV, decreasing to about $1$ at $m_X \simeq 52$\,keV, with maxima of $3.6$ at $m_{\phi'} = $$29$\,keV and
$2.5$ at $m_{Z'} = $$70$\,keV. Without any prior on $a$ the bounds weaken by a further $16\%$ ($\phi'$) and $4\%$ ($Z'$) at $21$\,keV.

\subsection{Distinguishing new physics scenarios in the beta decay spectrum}
\label{sec:comp}
The new physics scenarios discussed here both affect the beta decay spectrum, although there are some differences in how they do so.

The sterile neutrino modifies the spectrum through mixing as  a fraction
$|U_{e4}|^2$ of the active neutrino flux is replaced by a different kinematic factor
$E_\nu\sqrt{E_\nu^2 - m_4^2}\,\theta(E_\nu - m_4)$ instead of $E_\nu^2$.
The signal appears as a kink below the endpoint $T = Q - m_4$.
New  bosons, by contrast, add an additional decay channel,
modifying the spectrum across the full energy range.
Both hypotheses are normalized to the measured total \ce{^{14}C} rate, so
the fit is not driven by a net rate excess and all sensitivity comes from spectral
shape. What distinguishes them is the character of the deformation. The sterile-neutrino signal is a discontinuity in the spectral derivative, localized in three to four bins and no smooth deformation of the null hypothesis can reproduce it. By contrast, mediator-induced reshaping is smooth and broad and is therefore partly degenerate with the detector response.

Additionally,
the sterile kink becomes invisible for $m_4 > Q - T_\text{thr}
\approx 106$\,keV, with $T_\text{thr}=50$ keV, the analysis threshold.
BSM bosons are similarly limited by kinematics ($m_X < Q$), but because
the shape distortion extends to lower energies, the sensitivity degrades
more gradually near the endpoint.

Comparing coupling strengths across scenarios is illustrative only, since
$|U_{e4}|$ and $g_X$ parametrize different physics.  For
$m < 50$\,keV, the $\phi'$ constraint
$g_{\phi'} \lesssim 0.5$ exceeds the
sterile sensitivity $|U_{e4}| \lesssim 0.05$--$0.11$ by a factor of five to ten,
while the $Z'$ limit is weaker than the sterile one by a factor of three at $30$\,keV.
At lower masses only the mediators remain constrained, since the sterile distortion
vanishes as $m_4 \to 0$, while the $Z'$ rate grows as $1/m_{Z'}^2$.

\section{Details of decay rate calculations}
\label{sec:details_xsec}
We collect here the four-body phase-space expressions used in the main text,
following Ref.~\cite{Arcadi:2018xdd} and adapting them from tritium to
\ce{^{14}C}.

\suppsection{Gamow--Teller transition}

The decay ${}^{14}\text{C}(0^+) \to {}^{14}\text{N}(1^+)$ is a pure
Gamow--Teller transition with $\Delta J = 1$ and no parity change. 
In the decomposition of the hadronic weak current,
\begin{equation}
J^\mu_\text{had}
= \overline{\Psi}_{{}^{14}\text{N}}
\left(g_V \gamma^\mu - g_A \gamma^\mu\gamma^5\right)
\Psi_{{}^{14}\text{C}},
\end{equation}
the Fermi matrix element vanishes, $M_F=0$, so the vector-current contribution to the leading, allowed decay amplitude is absent. This is also kinematically enforced as the isobaric analogue $0^+$, $T=1$ state, the would-be final state of a 
 superallowed Fermi transition, lies at $2.313$\,MeV in \ce{^{14}N}~\cite{Ajzenberg-Selove:1991zdi},
more than an order of magnitude above $Q$, so the Fermi channel is 
closed.
The transition is therefore governed by the axial Gamow--Teller matrix element while the coupling constants themselves remain $g_V \simeq 1$ and $g_A \simeq 1.2723$.

\suppsection{Kinematic variables}

In the rest frame of the parent nucleus $\mathcal{A}$ we define the invariant mass squared of the recoiling system and the invariant mass squared of the
($\bar\nu$, $X$) pair, $M_{12}^2$, as
\begin{align}
s  &\equiv m_\mathcal{A}^2 - 2 E_e m_\mathcal{A} + m_e^2, \label{eq:s_def}\\
M_{12}^2 &\equiv (p_\nu + p_X)^2 \in \big[m_X^2,\;
(\sqrt{s} - m_\mathcal{B})^2\big], \label{eq:M12_def}
\end{align}
where $E_e$ is the total electron energy, $m_\mathcal{B}$ the daughter mass, and
$m_X$ the mediator mass.  Requiring the daughter nucleus
on-shell fixes the upper limit
\begin{equation}
M_{12,\max}^2(E_e) = \left(\sqrt{s} - m_\mathcal{B}\right)^2 ,
\end{equation}
and the electron endpoint is reached at $M_{12} = m_X$,
\begin{equation}
E_{e,\max} = \frac{m_\mathcal{A}^2 + m_e^2
- (m_\mathcal{B} + m_X)^2}{2 m_\mathcal{A}}.
\end{equation}

The triangle function
\begin{equation}
\lambda(a,b,c) \equiv a^2 + b^2 + c^2 - 2ab - 2ac - 2bc
\label{eq:triangle}
\end{equation}
enters Eq.~\eqref{eq:integrand_phi} through
$\sqrt{\lambda(s, M_{12}^2, m_\mathcal{B}^2)}$. 

\suppsection{Standard Model rate}
\label{subsec:SM_rate}

The SM decay rate for ${}^{14}\text{C} \to {}^{14}\text{N} + e^- + \bar\nu_e$,
including the Coulomb, screening, radiative and shape-factor corrections, is
\begin{equation}
\frac{d\Gamma_\text{SM}}{dE_e}
= \frac{G_F^2 |V_{ud}|^2 g_A^2}{2\pi^3}\,
p_e E_e (Q - T)^2\, F(Z_D, E_e - V_0)\, R^\prime(E_e)\, C(E_e),
\label{eq:SM_exact}
\end{equation}
with $T = E_e - m_e$ and $p_e = \sqrt{E_e^2 - m_e^2}$. The factor $(Q-T)^2$ is the
neutrino phase space, $G_F$ is the Fermi constant, $|V_{ud}|$ is a CKM matrix element,
and $C(E_e)$ is the shape factor of Eq.~\eqref{eq:shape}.
We use the relativistic Fermi function~\cite{Ludl:2016ane,Arcadi:2018xdd}
\begin{equation}
F(Z_D, E_e) = 2(1+\gamma)\,
\frac{e^{\pi y}}{(2 p_e R_N)^{2(1-\gamma)}}\,
\frac{|\Gamma(\gamma + i y)|^2}{\Gamma(2\gamma+1)^2},
\qquad
\gamma \equiv \sqrt{1 - (Z_D\alpha)^2},
\qquad
y \equiv \frac{Z_D \alpha E_e}{p_e},
\label{eq:fermi_rel}
\end{equation}
where $\Gamma$ is the Gamma function, and $Z_D = 7$, $R_N \simeq 2.88$\,fm for
\ce{^{14}N}. The finite-nuclear-size correction is contained in the factor
$(2 p_e R_N)^{2(\gamma-1)}$ and is not applied as a separate factor.

Atomic screening, not included in Ref.~\cite{Arcadi:2018xdd}, enters as the energy shift
$E_e \to E_e - V_0$ inside the Fermi function $F$, with $V_0$ given by
Eq.~\eqref{eq:screening}. The electron is created inside the electron cloud of the
daughter atom and works against its repulsive potential, so its kinetic energy near the
nucleus is lower than the asymptotic value. The shift applies inside $F$ only; the
phase-space factor, the shape factor, and the endpoint condition which limits the mass of
the new particle to be on-shell use the unshifted energy.

\suppsection{Radiative corrections}
\label{subsec:radiative}

The first-order outer radiative correction to allowed $\beta$ decay reads
\cite{Sirlin:1967zza}
\begin{equation}
R(E) = 1 + \frac{\alpha}{2\pi}\, g(E, E_0),
\label{eq:Rrad}
\end{equation}
with $E_0$ the maximal total electron energy and
\begin{align}
g(E,E_0) &= 3\ln\frac{m_p}{m_e} - \frac{3}{4}
+ 4\left(\frac{\tanh^{-1}\beta}{\beta} - 1\right)
\left[\frac{E_0 - E}{3E} - \frac{3}{2}
+ \ln\frac{2(E_0-E)}{m_e}\right] \nonumber\\
&\quad + \frac{4}{\beta}\,L\!\left(\frac{2\beta}{1+\beta}\right)
+ \frac{\tanh^{-1}\beta}{\beta}
\left[2\left(1+\beta^2\right) + \frac{(E_0-E)^2}{6E^2}
- 4\tanh^{-1}\beta\right],
\label{eq:sirlin_g}
\end{align}
where $\beta = p_e/E_e$, $m_p$ is the proton mass and
$L(x) = \int_0^x dt\, \ln(1-t)/t$ is the Spence function.

Equation~\eqref{eq:sirlin_g} assumes that the real inner-bremsstrahlung (IB) photons,
emitted in a small fraction of the decays, escape the detector. This is not the case in a
liquid scintillator, where a photon with $k < Q = 156$\,keV has an attenuation length of
$\ord{10}$\,cm, orders of magnitude smaller than the size of the Borexino or JUNO active
volumes. The photon is therefore absorbed within the same event and its energy is summed
with that of the electron, so that the appropriate correction is the calorimetric
one~\cite{Wietfeldt:1994hw}
\begin{equation}
R'(E) = 1 + R(E) - R_{\rm IB}(E),
\label{eq:Rprime}
\end{equation}
where $R_{\rm IB}$ is the contribution of real photon emission to Eq.~\eqref{eq:Rrad}, 
\begin{equation}
\begin{split}
R_{\rm IB}(E) = 1 + \left(F(Z_D,W)\frac{dP_F(W)}{dW}\right)^{-1}
\Bigg[& \int_W^{W_0}\! dW'\, F(Z_D,W)
\left(\frac{dP_F(W')}{dW'}\right)
\left(\frac{d\Phi(W', k = W' - W)}{dk}\right) \\
- & \int_1^{W}\! dW'\, F(Z_D,W')
\left(\frac{dP_F(W)}{dW}\right)
\left(\frac{d\Phi(W, k = W - W')}{dk}\right)\Bigg],
\end{split}
\label{eq:RIB}
\end{equation}
with $W = E/m_e$, $W_0 = E_0/m_e$, $dP_F(W) = pW(W_0-W)^2 dW$ the uncorrected Fermi
phase-space factor, and the IB photon spectrum~\cite{Knipp1936}
\begin{equation}
d\Phi(W_i,k) = \frac{\alpha}{\pi k}\left(\frac{p_f}{p_i}\right)
\left[\frac{W_i^2 + W_f^2}{W_i p_f}\,\ln\left(W_f + p_f\right) - 2\right] dk\,,
\label{eq:knipp}
\end{equation}
where $W_f$ and $p_f$ are the energy and momentum of the electron after the emission of
the photon. The first integral in Eq.~\eqref{eq:RIB} gives the relative probability that
an electron is left with energy $W$ after emitting an IB photon, the second  gives the
probability that an electron created with energy $W$ ends up at lower energy. 

\suppsection{The $W_A$ structure function}
\label{subsec:WA}
As the \ce{^{14}C} decay is purely GT, out of the terms proportional to 
$g_V^2 m_\mathcal{A} W_V,~ 2 g_V g_A W_{VA},~ g_A^2 m_\mathcal{A} W_A$,
only  the term with $g_A^2 m_\mathcal{A} W_A$ survives in the matrix element, with $m_\mathcal{A}$ the parent mass.

Integrating over the neutrino and boson angles leaves the hadronic information
in $W_V$, $W_{VA}$ and $W_A$ (Eqs.~A5--A8 of Ref.~\cite{Arcadi:2018xdd}). For
a pure GT transition only
\begin{equation}
W_A(E_e, M_{12}^2) \equiv W_V\big|_{m_\mathcal{B} \to -m_\mathcal{B}}
\end{equation}
contributes, the sign flip implementing the axial current, with
\begin{align}
W_V(E_e, M_{12}^2) &=
-6 m_\mathcal{A}^2 m_\mathcal{B}\, s\,
(s + M_{12}^2 - m_\mathcal{B}^2) \notag\\
&\quad + m_\mathcal{A}\bigl[
-2s^2(4(M_{12}^2 + m_\mathcal{B}^2) + m_e^2)
+ 4m_e^2(M_{12}^2 - m_\mathcal{B}^2)^2 \notag\\
&\qquad\quad
+ s\bigl((M_{12}^2 - m_\mathcal{B}^2)^2
- 2m_e^2(M_{12}^2 + m_\mathcal{B}^2)\bigr)
+ 7s^3 \bigr] \notag\\
&\quad + 6 m_\mathcal{B}\, s\,(s + m_e^2)
(s + M_{12}^2 - m_\mathcal{B}^2) \notag\\
&\quad + (2E_e - m_\mathcal{A})\bigl[
s^2\bigl(m_e^2 - 7(M_{12}^2 + m_\mathcal{B}^2)\bigr) \notag\\
&\qquad\quad
+ s\bigl(m_e^2(M_{12}^2 + m_\mathcal{B}^2)
- (M_{12}^2 - m_\mathcal{B}^2)^2\bigr)
+ 8s^3
- 2m_e^2(M_{12}^2 - m_\mathcal{B}^2)^2 \bigr] \notag\\
&\quad + m_\mathcal{A}^3\bigl[
(M_{12}^2 + m_\mathcal{B}^2)\,s + s^2
- 2(M_{12}^2 - m_\mathcal{B}^2)^2 \bigr].
\label{eq:WV}
\end{align}

\suppsection{Pseudoscalar emission}

The relevant vertex for pseudoscalar emission in beta-decay is
$\mathcal{L}_{\phi'} = i g_{\phi'}\,\bar\nu\,\gamma^5\,\nu\,\phi'$.
For a pure GT transition the integrand over $M_{12}^2$ is
\begin{equation}
\frac{d^2\Gamma_{\phi'}}{dE_e\,dM_{12}^2}
= \frac{G_F^2 |V_{ud}|^2 g_{\phi'}^2\;
p_e\,\bigl(M_{12}^2 - m_{\phi'}^2\bigr)^2}
{3072\pi^5\, (M_{12}^2)^3\, m_\mathcal{A}\, s^3}
\; g_A^2\, m_\mathcal{A}\, W_A(E_e, M_{12}^2)
\; \sqrt{\lambda(s, M_{12}^2, m_\mathcal{B}^2)} .
\label{eq:integrand_phi}
\end{equation}
The mediator mass enters the phase-space numerator through
$(M_{12}^2 - m_{\phi'}^2)^2$ and the parent mass $m_\mathcal{A}$ multiplies the
structure function. The differential rate is
\begin{equation}
\frac{d\Gamma_{\phi'}}{dE_e}
= \int_{m_{\phi'}^2}^{M_{12,\max}^2(E_e)}
\frac{d^2\Gamma_{\phi'}}{dE_e\,dM_{12}^2}\,dM_{12}^2
\; F(Z_D, E_e - V_0).
\label{eq:rate_phi}
\end{equation}
In the soft limit the integrand scales as $(M_{12}^2)^{-1}$. When
$M_{12}^2 \to m_{\phi'}^2 \to 0$, the numerator approaches $M_{12}^4$ while
$W_A$ and $\sqrt{\lambda}$ remain finite and nonzero. 
The rate therefore carries a collinear
logarithm rather than approaching a constant, regulated by the neutrino mass.

\suppsection{Vector emission}
\label{subsec:modelC_exact}

The vertex governing the emission of a vector boson in beta decay is
$\mathcal{L}_{Z'} = g_{Z'}\,\bar\nu\,\gamma^\mu P_L\,\nu\,Z'_\mu$.
The polarization sum for a massive $Z'$,
\begin{equation}
\sum_\lambda \varepsilon_\mu^{(\lambda)} \varepsilon_\nu^{(\lambda)*}
= -g_{\mu\nu} + \frac{k_\mu k_\nu}{m_{Z'}^2},
\end{equation}
contains the longitudinal term $k_\mu k_\nu / m_{Z'}^2$. The rate for emission of a vector 
follows from the one for pseudoscalar emission \cite{Arcadi:2018xdd},

\begin{equation}
\frac{d^2\Gamma_{Z'}}{dE_e\,dM_{12}^2}
= \frac{g_{Z'}^2\,\bigl(M_{12}^2 + 2 m_{Z'}^2\bigr)}
{g_{\phi'}^2\, m_{Z'}^2}\;
\frac{d^2\Gamma_{\phi'}}{dE_e\,dM_{12}^2},
\label{eq:integrand_C}
\end{equation}
with $m_{\phi'} \to m_{Z'}$ everywhere. Two limits follow. For
$m_{Z'} \to 0$ the accessible $M_{12}^2$ range extends far above $m_{Z'}^2$,
the factor reduces to $M_{12}^2/m_{Z'}^2$, and the longitudinal mode
dominates, giving a rate that grows as $1/m_{Z'}^2$. For $m_{Z'}$ near the
kinematic limit the phase space closes, $M_{12}^2 \to m_{Z'}^2$, and the
factor tends to $3$ corresponding to the three polarizations of a massive vector against one
pseudoscalar degree of freedom. 

The contrast between a logarithmic enhancement for the pseudoscalar and a
power-law $1/m_{Z'}^2$ for the vector reflects the non-conservation of the
left-handed neutrino current
~\cite{Dror:2017ehi,Dror:2017nsg}.

\end{document}